\documentclass[11pt,letterpaper]{article}
\usepackage[margin=1in]{geometry}
\ifdefined\XeTeXversion\else
  \ifdefined\directlua\else\usepackage[T1]{fontenc}\usepackage{lmodern,microtype}\fi
\fi
\usepackage{amsmath,amssymb,amsthm,mathtools,booktabs,enumitem}
\usepackage{xcolor,graphicx,tikz}
\usepackage{float}
\usetikzlibrary{arrows.meta,positioning,calc,fit,backgrounds}
\definecolor{ink}{RGB}{29,61,96}
\definecolor{sea}{RGB}{0,106,96}
\definecolor{rust}{RGB}{164,61,16}
\definecolor{rulegray}{RGB}{104,112,120}
\usepackage[unicode,colorlinks=true,linkcolor=blue!53!black,citecolor=blue!53!black,
 urlcolor=blue!56!black,bookmarksnumbered=true,bookmarksdepth=2]{hyperref}
\hypersetup{pdftitle={A Uniform Polynomial Kernel for Interval Edge Deletion, Completion, and Editing},
pdfauthor={Zimo Sheng and Mingyu Xiao},
pdfkeywords={interval graphs, weighted interval edge editing, edge deletion, interval completion, kernelization, parameterized complexity}}
\setlist{topsep=4pt,itemsep=2pt,parsep=1pt}
\setlist[enumerate,1]{label=\textup{(\alph*)},leftmargin=2em}
\theoremstyle{plain}
\newtheorem{theorem}{Theorem}[section]
\newtheorem{observation}[theorem]{Observation}
\newtheorem{lemma}[theorem]{Lemma}
\newtheorem{proposition}[theorem]{Proposition}
\newtheorem{claim}{Claim}[section]

\newtheorem{corollary}[theorem]{Corollary}
\theoremstyle{definition}

\newtheorem*{localdef}{Definition}
\newenvironment{claimproof}{\begin{proof}[Proof of the claim]}{\end{proof}}
\newcommand{\IED}{\textnormal{\textsc{Interval Edge Deletion}}}
\newcommand{\IEE}{\textnormal{\textsc{Interval Edge Editing}}}
\newcommand{\IEC}{\textnormal{\textsc{Interval Edge Completion}}}
\newcommand{\WIEE}{\textnormal{\textsc{Weighted Interval Edge Editing}}}
\newcommand{\prob}[1]{\textnormal{\textsc{#1}}}
\newcommand{\proofstep}[1]{\par\smallskip\noindent\textbf{#1}\enspace\ignorespaces}
\newcommand{\stmtref}[3][]{\mbox{\hyperref[#3]{#2~\ref*{#3}#1}}}

\newcommand{\lem}[2][]{\stmtref[#1]{Lemma}{#2}}
\newcommand{\thm}[2][]{\stmtref[#1]{Theorem}{#2}}

\newcommand{\prp}[2][]{\stmtref[#1]{Proposition}{#2}}
\newcommand{\obs}[2][]{\stmtref[#1]{Observation}{#2}}
\newcommand{\fig}[2][]{\mbox{\hyperlink{view-#2}{Figure~\ref*{#2}#1}}}
\newcommand{\sect}[1]{\stmtref{Section}{#1}}
\newcommand{\sectpair}[2]{\mbox{\hyperref[#1]{Sections~\ref*{#1}} and~\hyperref[#2]{\ref*{#2}}}}
\newcommand{\sectrange}[2]{\mbox{\hyperref[#1]{Sections~\ref*{#1}}--\hyperref[#2]{\ref*{#2}}}}
\newcommand{\eqnref}[1]{\mbox{\hyperref[#1]{\textup{(\ref*{#1})}}}}
\newcommand{\tab}[1]{\mbox{\hyperref[#1]{Table~\ref*{#1}}}}
\DeclareMathOperator{\opt}{opt}

\newcommand{\Del}{\mathbin{\triangle}}
\newcommand{\RR}[1]{\hyperref[rr:#1]{Reduction~Rule~#1}}
\newcommand{\rrhead}[1]{\textbf{#1.}\enspace\ignorespaces}
\newcommand{\overviewrule}[1]{\par\medskip\noindent\rrhead{\RR{#1}}}
\newcommand{\formalrule}[1]{\par\medskip\noindent\phantomsection\label{rr:#1}\rrhead{Reduction Rule~#1}}
\newcommand{\adj}[1]{\mathcal{V}(#1)}
\newcommand{\Din}{D_{\mathrm{in}}}
\newcommand{\Dout}{D_{\mathrm{out}}}
\newcommand{\doi}[1]{\href{https://doi.org/#1}{\nolinkurl{doi:#1}}}
\tikzset{every picture/.style={font=\normalsize},
  flow/.style={-{Stealth[length=1.8mm,width=1.45mm]},semithick,ink},
  cut/.style={densely dashed,rulegray,thin},
  iv/.style={line width=1.13pt,line cap=round},
  point/.style={circle,fill=ink,inner sep=0pt,minimum size=4.5pt},
  vtx/.style={circle,draw=ink,fill=white,inner sep=.8pt,minimum size=5.5mm},
  panel/.style={font=\normalsize\bfseries,anchor=west},
  box/.style={draw=ink!72,rounded corners=1.8pt,align=center,inner sep=5pt,fill=ink!3}}
\newcommand{\figcap}[1]{\caption{\normalsize #1}}
\providecommand{\email}[1]{\ifdefined\XeTeXversion\href{mailto:#1}{\texttt{#1}}\else#1\fi}
\newcommand{\tabcap}[1]{\caption{\normalsize #1}\vspace{5pt}}
\title{A Uniform Polynomial Kernel for \\[2pt]Interval Edge Deletion, Completion, and Editing}
\author{Zimo Sheng$^1$, Mingyu Xiao$^2$\\[.5em]
$^1$Anhui University\\
$^2$University of Electronic Science and Technology of China\\[.5em]
\email{shengzimo2016@gmail.com}
\qquad\email{myxiao@gmail.com}}
\date{}
\begin{document}
\maketitle

\begin{abstract}
\normalsize\hyphenpenalty=5000
In \textsc{Weighted Interval Edge Editing} (WIEE), we are given a graph $G$, positive integer costs $x$ and $y$ for deleting and adding an edge, respectively, and a nonnegative integer budget $k$. The task is to transform $G$ into an interval graph by deleting and adding edges at a total cost of at most $k$. WIEE generalizes three classical graph modification problems: \textsc{Interval Edge Editing} (IEE), \textsc{Interval Edge Deletion} (IED), and \textsc{Interval Edge Completion} (IEC), by setting $(x,y)=(1,1)$, $(1,k+1)$, and $(k+1,1)$, respectively. In this paper, we present the first polynomial kernel for WIEE, which is deterministic and has $O(k^{17})$ vertices and $O(k^{23})$ edges. Our result yields the first polynomial kernels for both IEE and IED, thereby resolving two open questions simultaneously. For IEC, it improves the vertex bound of the best known deterministic kernel from $O(k^{36})$ to $O(k^{17})$.
 Our kernelization exploits the existence of an interval vertex modulator of size at most $k$ in every yes-instance and the consecutive ordering of maximal cliques in interval graphs. The key idea is to bound both the size of each maximal clique and the length of such an ordering.
\end{abstract}

\section{Introduction}\label{sec:intro}

Graph modification problems constitute a broad family of problems in graph algorithms, with applications in areas such as data clustering and network analysis~\cite{CDFG23}. Given a graph and a target graph class, the task is to transform the input graph into a graph in the target class by performing a limited number of modification operations. Different operations give rise to different problems, including vertex deletion, edge deletion, edge completion, and edge editing. The last three variants allow only edge deletions, only edge additions, or both types of operations, respectively~\cite{NSS01,CDFG23}. They have traditionally been studied separately, even when the target graph class is the same.

In this paper, we consider a unified model for the three edge modification variants by assigning possibly different positive integer costs $x$ and $y$ to edge deletions and edge additions, respectively. This model is natural in applications where the two operations may incur different costs. From a theoretical perspective, it provides a common framework for studying all three variants together. We focus on modification into the class of interval graphs.

A graph is an \emph{interval graph} if its vertices can be represented by closed intervals on the real line such that two distinct vertices are adjacent if and only if their intervals intersect. Interval graphs can be recognized in $O(n+m)$ time, where $n$ and $m$ denote the numbers of vertices and edges, respectively~\cite{BL76}. We formally define our problem as follows.

\begin{center}
\begin{minipage}{.954\linewidth}
\hrule height .65pt
\vspace{5pt}
\noindent\textbf{\WIEE{} (WIEE)}\par
\smallskip
\noindent\textbf{Input.} A simple undirected graph $G=(V,E)$, a nonnegative integer $k$, and two positive integers $x$ and $y$.\par
\noindent\textbf{Parameter.} $k$.\par
\noindent\textbf{Question.} Are there sets $D\subseteq E$ and $A\subseteq\binom{V}{2}\setminus E$ such that $G-D+A$ is an interval graph and $x|D|+y|A|\leq k$?\par
\vspace{5pt}
\hrule height .65pt
\end{minipage}
\end{center}

The choices $(x,y)=(1,1)$, $(1,k+1)$, and $(k+1,1)$ yield three classical problems: \IEE{} (IEE), \IED{} (IED), and \IEC{} (IEC), respectively. IEC is also known as \prob{Interval Completion}.

All three problems are NP-complete~\cite{BBD06,GGKS95,KF79}. A central question is whether they are \emph{fixed-parameter tractable} (FPT) with respect to $k$, that is, whether they can be solved in $f(k)|\mathcal I|^{O(1)}$ time for a computable function $f$, where $\mathcal I$ denotes the input instance.

Among these problems, IEC, which is closely related to matrix profile minimization and graph searching~\cite{KST99,FG00}, has been particularly well studied. Villanger et al.~\cite{VHPT09} gave the first FPT algorithm, running in $O(k^{2k}n^3m)$ time. Cao~\cite{Cao16} obtained a single-exponential algorithm, and Bliznets et al.~\cite{BFPP18} subsequently gave a subexponential algorithm running in $2^{O(\sqrt{k}\log k)}n^{O(1)}$ time. The parameterized complexity of IED was first considered by Bodlaender et al.~\cite{BDF95}. Cao~\cite{Cao16} gave a $k^{O(k)}(n+m)$-time algorithm for IED. Thus both IEC and IED are fixed-parameter tractable, whereas the fixed-parameter tractability of IEE remained open~\cite{Cao16,CDFG23}.

Another fundamental question is whether these problems admit \emph{polynomial kernels}, that is, polynomial-time reductions to equivalent instances of size polynomial in $k$~\cite{FLSZ19}. Polynomial kernels are known for related problems such as \prob{Interval Vertex Deletion}~\cite{ALMSZ23} and \prob{Proper Interval Completion}~\cite{BP13}. For IEC, Sheng, Bai, and Xiao~\cite{SBX26} recently obtained a deterministic kernel with $O(k^{36})$ vertices and a randomized kernel with $\widetilde O(k^{18})$ vertices. However, whether IED and IEE admit polynomial kernels remained open~\cite{CDFG23,SBX26}.

The existing kernels for IEC are based on a reduction to \prob{Odd Cycle Transversal} (OCT)~\cite{SBX26}. This reduction uses the fact that every input edge must be preserved to impose constraints on the relative order of intervals. Allowing deletions changes the situation substantially: deleting a single edge may remove many constraints, whereas keeping it may require several additions. This interaction motivates a different kernelization approach that handles both operations within a single framework.

\subsection{Our Results}\label{sec:results}

We present the first polynomial kernel for WIEE. In fact, we obtain a stronger, uniform guarantee: the algorithm constructs the reduced graph using only $G$ and $k$, and the same reduced graph works for every choice of positive integer costs $x$ and $y$.

\begin{theorem}\label{th:main}
There is a deterministic polynomial-time algorithm that, given a graph $G$ and a nonnegative integer $k$, constructs a graph $G'$ with $O(k^{17})$ vertices and $O(k^{23})$ edges such that, for all positive integers $x$ and $y$,
\[
   \min\{k+1,\opt_{x,y}(G)\}=\min\{k+1,\opt_{x,y}(G')\},
\]
where $\opt_{x,y}(G)$ is the minimum cost of turning $G$ into an interval graph when deleting an edge costs $x$ and adding an edge costs $y$.
\end{theorem}

Thus, for every pair of positive integer costs, either both optima exceed $k$ or the two optima are equal. In particular, the same reduced graph gives an equivalent instance of each of IEE, IED, and IEC.

\begin{corollary}\label{co:kernels}
\IEE{}, \IED{}, and \IEC{} admit a common deterministic polynomial kernel with $O(k^{17})$ vertices and $O(k^{23})$ edges. In particular, \IEE{} is fixed-parameter tractable when parameterized by the total number $k$ of edits.
\end{corollary}
\begin{proof}
We can get the results by directly applying \thm{th:main} with $(x,y)=(1,1)$, $(1,k+1)$, and $(k+1,1)$, respectively. 
Since \IEE{} has a polynomial kernel, it is 
fixed-parameter tractable~\cite{FLSZ19}.
\end{proof}

This resolves the open kernelization questions for IED and IEE, establishes the fixed-parameter tractability of IEE, and improves the deterministic kernel for IEC~\cite{SBX26} in both the number of vertices and the number of edges.

\subsection{Technical Overview}\label{sec:kernel}

Our kernelization has two main goals: to shrink large cliques and to reduce the number of vertices appearing along a long sequence of maximal cliques (cliques not properly contained in any other clique). We achieve these goals using three reduction rules. By a solution, we mean an interval graph obtained by editing the input within budget. A rule is \emph{safe} if, for every admissible pair of costs $x,y$, a solution on either side of the reduction can be transferred to the other without increasing its cost. All three rules are selected using only the input graph $G$ and the budget $k$.

\paragraph{The starting point: a small set $X$.}
The key observation is that every edge modification affects only its two endpoints. Since each modification costs at least one, a solution of cost at most $k$ modifies at most $k$ vertex pairs. We call a vertex \emph{touched} if it is an endpoint of a modified pair, and \emph{untouched} otherwise. There are at most $2k$ touched vertices, and every untouched vertex keeps its original neighborhood. For a vertex set $X$, we write $G-X$ for the graph obtained by removing $X$ and its incident edges; we write $G-v$ when $X=\{v\}$.

\begin{observation}\label{ob:modulator}
For every yes-instance $(G,k,x,y)$ of WIEE, there is a set $X\subseteq V(G)$ of at most $k$ vertices such that $G-X$ is an interval graph.
\end{observation}
\begin{proof}
Let $H$ be an interval graph obtained from $G$ at cost at most $k$. Since $x,y\ge 1$, at most $k$ vertex pairs were edited. Put one endpoint of each edited pair in $X$. No pair of vertices outside $X$ was edited, so $G-X=H-X$. Since interval graphs are closed under vertex deletion, $H-X$ and hence $G-X$ is an interval graph.
\end{proof}

The problem \prob{Interval Vertex Deletion} asks for a smallest set of vertices whose removal leaves an interval graph. Its $8$-approximation algorithm~\cite{Cao16} finds such a set $X$ with $|X|$ at most eight times the minimum possible size. By \obs{ob:modulator}, its output has size at most $8k$ in every yes-instance. If $|X|>8k$, we can therefore reject the instance for all admissible costs. It remains to bound the number of vertices in the interval graph $G-X$.

An \emph{interval representation} of an interval graph consists of one closed interval on the real line for each vertex, such that the intervals of two distinct vertices intersect if and only if the vertices are adjacent. Consider an interval representation of $G-X$, as illustrated in \fig{fig:sweep}. Sweep a point from left to right along the real line. The intervals containing the point form a clique. Since pairwise intersecting intervals have a common point, every maximal clique is encountered during the sweep. Let $M_1,\ldots,M_t$ denote the distinct maximal cliques in the order in which they are encountered. The maximal cliques containing any given vertex occur consecutively because the sweep passes through its interval just once. Such an ordering, called a \emph{clique path}, can be constructed in polynomial time~\cite{FG65,BL76}. We refer to each clique position as a \emph{column}, and to a consecutive sequence of columns as a \emph{block}. Thus each vertex occupies a block of the clique path.

Our first goal is to bound the size of every maximal clique. A bound on clique size alone is insufficient, since the clique path can still be arbitrarily long. Our second goal is therefore to partition the clique path into a bounded number of consecutive segments, called \emph{pieces}, each containing a bounded number of distinct vertices. Every vertex of $G-X$ belongs to a maximal clique, and a vertex may appear in several cliques of one piece. The product of the number of pieces and the maximum number of distinct vertices in a piece therefore bounds the total number of vertices, even though a vertex may be counted in several pieces. This strategy is related to that used in the kernel for \prob{Proper Interval Vertex Deletion}~\cite{FSV13}.

\begin{figure}[!htb]
\hypertarget{view-fig:sweep}{}
\centering
\begin{tikzpicture}[x=1pt,y=1pt,
   cpTitle/.style={inner sep=0pt,font=\normalsize\bfseries},
   cpLabel/.style={inner sep=0pt,font=\normalsize},
   cpBar/.style={line cap=round,line width=1.26pt},
   cpBrace/.style={line width=.66pt,rounded corners=1.4pt}]
\definecolor{cpNavy}{RGB}{34,65,113}
\definecolor{cpTeal}{RGB}{0,103,91}
\definecolor{cpGray}{RGB}{113,126,144}
\definecolor{cpInk}{RGB}{52,62,77}
\path[use as bounding box] (0,0) rectangle (450,151);
\node[cpTitle,cpNavy] at (145,143) {First goal};
\node[cpTitle,cpTeal] at (305,143) {Second goal};
\node[cpLabel,cpInk] at (145,128) {Shrinking large cliques};
\node[cpLabel,cpInk] at (305,128) {Shortening clique paths};
\draw[cpNavy,line width=.75pt] (145,118)--(145,109);
\fill[cpNavy] (145,109) circle (1.48pt);
\draw[cpBrace,cpTeal,line width=.8pt] (250,108)--(250,113)--(360,113)--(360,108);
\fill[cpNavy!10,rounded corners=2.6pt] (135,29) rectangle (155,104);
\fill[cpTeal!7,rounded corners=2.6pt] (250,29) rectangle (360,104);
\draw[cpGray!90,line width=.68pt] (25,32)--(425,32);
\foreach \i in {1,...,11}{
  \pgfmathsetmacro{\px}{40*\i-15}
  \def\shade{cpGray!29}
  \def\ink{cpInk}
  \ifnum\i=4 \def\shade{cpNavy!57}\def\ink{cpNavy}\fi
  \ifnum\i>6 \ifnum\i<10 \def\shade{cpTeal!30}\def\ink{cpTeal}\fi\fi
  \draw[\shade,line width=.43pt] (\px,32)--(\px,103);
  \node[cpLabel,\ink] at (\px,19) {$M_{\i}$};
  \ifnum\i=4
    \fill[cpNavy] (\px,32) circle (2.14pt);
  \else
    \ifnum\i>6 \ifnum\i<10
      \fill[cpTeal] (\px,32) circle (2.14pt);
    \else \draw[cpGray,fill=white,line width=.78pt] (\px,32) circle (1.9pt);\fi
    \else \draw[cpGray,fill=white,line width=.78pt] (\px,32) circle (1.9pt);\fi
  \fi
}
\foreach \l/\r/\t in {%
  1/3/1,4/5/1,7/9/1,10/11/1,2/4/2,6/7/2,8/9/2,1/2/3,3/5/3,7/8/3,10/10/3,1/1/4,3/4/4,5/6/4,8/8/4,11/11/4,4/4/5,6/6/5,9/11/5%
}{
  \def\ink{cpGray}
  \ifnum\l<5 \ifnum\r>3 \def\ink{cpNavy}\fi\fi
  \ifnum\l<10 \ifnum\r>6 \def\ink{cpTeal}\fi\fi
  \pgfmathsetmacro{\xx}{40*\l-25}
  \pgfmathsetmacro{\yy}{110-14*\t}
  \pgfmathsetmacro{\xxend}{40*\r-5}
  \draw[cpBar,\ink] (\xx,\yy)--(\xxend,\yy);
  \fill[\ink] (\xx,\yy) circle (1.28pt) (\xxend,\yy) circle (1.28pt);
}
\node[cpLabel,cpTeal,anchor=east] at (247,97) {$v$};
\foreach \l/\r/\col in {1/3/cpGray,4/6/cpGray,7/9/cpTeal,10/11/cpGray}{
  \draw[cpBrace,\col] (40*\l-30,9)--(40*\l-30,5)--(40*\r,5)--(40*\r,9);
}
\end{tikzpicture}
\figcap{The five blue intervals form the maximal clique $M_4$. The three consecutive cliques $M_7,M_8,M_9$ form a piece containing six distinct vertices, shown in green. The vertex $v$ is counted once within this piece, although it belongs to all three cliques.}
\label{fig:sweep}
\end{figure}

\paragraph{Step 1: reducing large cliques.}
We first explain how to find a vertex that can be removed safely from a large clique. The \emph{closed neighborhood} of a vertex is the set consisting of the vertex itself and all its neighbors. A simple reduction applies when many vertices have identical closed neighborhoods.

\overviewrule{1} If at least $k+2$ vertices have the same closed neighborhood, remove any one of them.

All these vertices form a clique. After the removal, at least $k+1$ of them remain. In a solution of the smaller graph, at most $k$ of these vertices are incident with an edit between the clique of identical vertices and its exterior. Hence some remaining vertex has exactly its original neighbors outside this group. Give every vertex of the original group, including the removed one, a copy of that vertex's interval. This restores all original adjacencies involving the group and leaves all pairs outside it unchanged. In the other direction, any solution of the original graph restricts to a solution of the smaller graph. Thus \RR{1} is safe without increasing either type of edit.

Once \RR{1} stops, the same closed neighborhood occurs at most $k+1$ times. Nevertheless, a clique may still contain many vertices with different closed neighborhoods. Our second rule finds a vertex $v$ in such a clique that can be restored even if its neighborhood differs from those of all other vertices. To show safety, it suffices to transform any solution of $G-v$ into one for $G$ without introducing new edits.

\fig{fig:overviewsplice} illustrates the main difficulty using five vertices. The idea is to combine the solution of $G-v$ with a local interval representation constructed from the input graph, possibly using temporary edges. We do so by \emph{splicing}: viewing each representation as a sequence of columns (not necessarily maximal cliques), we replace a block of one representation by a copy of a block from the other. Below we use two nested regions, called the inner block and the outer block. In this example, $v$ must meet $s,p,q$ and avoid $z$. In the representation of the solution of $G-v$ (middle row), every interval meeting both $s$ and $p$ would also meet $z$, since $z$ extends farther to the right than $s$. Simply inserting a new interval for $v$ therefore fails. However, a local interval arrangement constructed from the input graph (top row) places the endpoints of $s$ and $z$ in the desired order: we can meet $s$ while avoiding $z$. The drawback is that $p$ and $q$ now overlap, creating an unwanted intersection.

\begin{figure}[!htb]
\hypertarget{view-fig:overviewsplice}{}
\centering
\begin{tikzpicture}[x=1cm,y=1cm,
   every node/.style={font=\normalsize,inner sep=1pt},
   ivline/.style={black!87,line width=1.15pt,line cap=round},
   boundary/.style={black!37,thin,densely dashed},
   span/.style={black!64,thin}]
\definecolor{spliceAccent}{RGB}{0,103,101}
\path[use as bounding box] (-3.66,-.15) rectangle (12.26,5.45);
\draw[span] (2,4.92)--(2,5.1)--(10,5.1)--(10,4.92);
\node[fill=white] at (6,5.1) {\strut Outer block};
\draw[span] (4.65,4.39)--(4.65,4.57)--(7.35,4.57)--(7.35,4.39);
\node[fill=white] at (6,4.57) {\strut Inner block};
\foreach \x in {2,10}{\draw[boundary] (\x,-.03)--(\x,4.92);}
\foreach \x in {4.65,7.35}{\draw[boundary] (\x,-.03)--(\x,4.39);}
\foreach \dy/\name/\ls/\rs/\lz/\rz/\rp/\lq/\rq in {
  3.21/{Local representation}/2/3.75/2.49/2.98/6.69/5.31/10,
  1.46/{Solution on $G-v$}/.12/3.14/2.53/3.56/5.58/6.42/11.94,
  .15/{Restored solution}/.12/3.75/2.49/2.98/5.58/6.42/11.94}{
  \begin{scope}[shift={(0,\dy)}]
   \node[anchor=west] at (-3.60,{.46+(\dy==1.46)*.22}) {\name};
   \draw[ivline] (\lz,.90)--(\rz,.90) (4.24,.90)--(\rp,.90);
   \draw[ivline] (\ls,.46)--(\rs,.46) (\lq,.46)--(\rq,.46);
   \node[anchor=east] at ({\lz-.08},.90) {$z$};
   \node[anchor=west] at ({\rs+.08},.46) {$s$};
   \node[anchor=east] at (4.16,.9) {$p$};
   \node[anchor=east] at ({\lq-.08},.46) {$q$};
  \end{scope}
}
\foreach \dy in {.15,3.21}{
  \draw[ivline,spliceAccent,line width=1.65pt] (3.36,\dy)--(8.55,\dy);
  \node[anchor=east,text=spliceAccent] at (3.28,\dy) {$v$};}
\end{tikzpicture}
\figcap{Restoring $v$ by two splices. The first splice separates $p$ and $q$ in the local representation. The second transfers the corrected outer block to the solution of $G-v$, allowing $v$ to meet $s,p,q$ and avoid $z$.}
\label{fig:overviewsplice}
\end{figure}

We combine the two representations by two such splices. First, copy the inner block of the solution into the local arrangement and let $v$ span it. This keeps $p$ and $q$ disjoint while preserving their contacts with $v$. Next, copy the corrected outer block back into the solution. The outer region also contains the relevant endpoints of $s$ and $z$, so $v$ can now meet $s$ without meeting $z$. The bottom row shows the resulting arrangement. The full argument finds regions in which both splices are safe, so that the restored representation uses only a subset of the original edits.

How can we choose $v$ and construct the local arrangement without knowing a solution? We look for a long sequence of pairwise intersecting intervals that is either \emph{increasing}, with both left and right endpoints strictly increasing, or \emph{nested}, with each interval properly containing the next. In either case, an interval between two others in the sequence contains their intersection and is contained in their union. This provides the two regions needed for the splices: the smaller intersection is a region that the middle interval spans, while the larger union is a region containing that interval and reaching all its neighbors.

To search for these sequences using only $G$, try each pair of adjacent vertices $a,b$ as potential first and last vertices. Keep only the vertices in the union of their closed neighborhoods and the edges between them (the induced subgraph), and turn the intersection of these neighborhoods into a clique. If the resulting graph is interval, we can construct a local interval representation in polynomial time. The added edges are temporary and serve only to find a local arrangement. In a solution in which $a$ and $b$ are untouched and have the same neighbors among touched vertices, every edited pair in the local subgraph lies in the intersection of their closed neighborhoods. Completing this intersection therefore eliminates all differences between the input and the solution within the local subgraph. Geometrically, this corresponds to contracting the overlap of the two intervals to a single point. This observation makes it possible to find a useful sequence directly from the input.

A sufficiently long sequence gives many choices on either side of a vertex selected near its middle. Because at most $2k$ vertices can be touched, suitable surrounding intervals for the two splices can still be found in any solution of the reduced graph, even though the algorithm chooses the vertex in advance. The case of nested intervals with common endpoints requires additional care, but the same two-splice principle applies.

\overviewrule{2} If the local search finds a sufficiently long increasing or nested sequence of vertices with unchanged closed neighborhoods, we can safely remove some vertex $v$ from it. Whenever at most $k$ edits turn $G-v$ into an interval graph, a subset of those edits suffices to turn $G$ into an interval graph.

This increases neither the number of deletions nor the number of additions. Consequently, the rule is safe for every pair of costs $x,y$.

To see how this bounds the size of a clique, consider its untouched vertices in a solution. Their intervals have a common point. Mark the endpoints of the at most $2k$ touched vertices. Two intervals in the clique that contain the same marked endpoints have the same neighbors among touched vertices. Since an interval contains a consecutive subsequence of at most $4k$ marked endpoints, there are only $O(k^2)$ such groups. Within each group, too many distinct closed neighborhoods would give either a long chain of neighborhoods strictly contained in one another or many pairwise incomparable neighborhoods, meaning that neither of any two contains the other. These two cases yield the nested and increasing sequences sought by \RR{2}, respectively. When \RR{2} stops, strict inclusion chains have length $O(k^2)$ and families of pairwise incomparable neighborhoods have size $O(k)$. Ranking neighborhoods by the length of a longest inclusion chain ending at them gives $O(k^2)$ ranks, each with $O(k)$ neighborhoods. Thus each group contributes $O(k^3)$ distinct closed neighborhoods. Counting the touched vertices separately gives $O(k^5)$ distinct closed neighborhoods in the clique. By \RR{1}, each neighborhood occurs at most $k+1$ times. We obtain the following bound.

\begin{lemma}\label{le:width}
If $(G,k,x,y)$ is a yes-instance to which neither \RR{1} nor \RR{2} applies, the vertices of every clique in $G$ have $O(k^5)$ distinct closed neighborhoods, each occurring at most $k+1$ times. In particular, every clique has $O(k^6)$ vertices.
\end{lemma}

\paragraph{Step 2: reducing long clique paths.}
Even after bounding clique size, the number of maximal cliques can be arbitrarily large. We address this by grouping consecutive cliques and shrinking the groups.

\medskip\noindent\emph{Partitioning the clique path.}
We would like to group together parts of $G-X$ whose vertices have the same neighbors in $X$. However, an arbitrary clique path need not expose these groups. For example, take two disjoint stars and let $X$ consist of their centers. Removing $X$ leaves isolated vertices, so every ordering of the leaves is a clique path. Alternating between leaves of the two stars changes the neighborhood in $X$ at every step. Ordering all the leaves of one star before those of the other gives only two groups. In general, we need to find a suitable ordering without violating the consecutive-clique property.

Consider two adjacent vertices of $G-X$ with different neighborhoods in $X$. If both are untouched, their intervals intersect in any solution, and an interval of some vertex of $X$ meets exactly one of them. Consequently, an endpoint of that interval of $X$ lies in the union of the two intersecting intervals. Pairwise disjoint regions of this kind require distinct endpoints. There are only $2|X|$ endpoints from $X$ and at most $2k$ touched vertices. In a yes-instance, this observation allows us to select $O(k)$ maximal cliques such that every adjacent pair with different neighborhoods in $X$ has at least one vertex in a selected clique. The selection is made from the input clique path by greedily choosing clique positions that meet the unions of such pairs of intervals.

We set aside the vertices in these selected cliques. By the clique-size argument, their closed neighborhoods have only $O(k^6)$ distinct values. In the clique path, vertices with the same closed neighborhood occupy identical intervals of clique positions. Marking the first and last positions of the vertices set aside thus creates only $O(k^6)$ marked positions. Between successive marks, the set of vertices set aside that span the region is constant. The other intervals in the region can be grouped into consecutive blocks, which we call \emph{uniform runs}. In each such run, all vertices outside the fixed spanning set have the same neighbors in $X$. Moreover, each column has a starting and an ending vertex outside that set: a vertex starts (resp., ends) at a column if that is the first (resp., last) column it occupies. We call these vertices the starting and ending \emph{witnesses} of the column. The \emph{external neighborhood} of a vertex set consists of the vertices outside it adjacent to at least one vertex of the set. Runs with the same external contacts can be placed together whenever this does not break the consecutive occurrence of any vertex.

Here we use a simple but useful counting principle. Suppose several connected components are pairwise nonadjacent, and consider their external neighborhoods in a fixed set of vertices outside them. Except for at most $2k$ components containing a touched vertex, these components occupy pairwise disjoint intervals in a solution. Reading them from left to right, each fixed outside interval meets a consecutive sequence of components, so it accounts for at most two changes in their external neighborhoods. Outside vertices with identical closed neighborhoods can be represented by a single vertex for this count. This bounds the number of distinct external neighborhoods by a linear function of the number of distinct closed neighborhoods of the relevant outside vertices, plus $O(k)$. Applying this principle to the runs that can be moved gives a rearranged clique path with $O(k^6)$ pieces. Each piece is either a single maximal clique or a run in which the vertices other than a fixed spanning set agree on their neighborhood in $X$.

\medskip\noindent\emph{Why identical external neighborhoods are not enough.}
Within a long run, we aim to replace many connected components with the same external neighborhood by a small clique. If we remove a group of such components, their internal structure may nevertheless matter in a solution. Unlike in the edge-completion variant, paying for a deletion can be cheaper than paying for several additions. We must preserve this trade-off for all editing costs.

In \fig{fig:trade}, the local vertices induce the path $a,u,v,b$ in the input graph. The three outside vertices $z_1,z_2,z_3$ have no neighbors on the path. Suppose that their intervals must lie between $a$ and $b$ in a solution that keeps the two edges $au$ and $vb$. If $uv$ is also kept, the intervals of the four path vertices cover the entire region between $a$ and $b$, forcing at least one new edge incident with each of $z_1,z_2,z_3$. On the other hand, deleting $uv$ can make room for all three outside intervals without such additions.

\begin{figure}[!htb]
\hypertarget{view-fig:trade}{}
\centering
\begin{tikzpicture}[x=1pt,y=1pt,
    every node/.style={inner sep=0pt,font=\normalsize},
    trBase/.style={line width=1.2pt,line cap=round,draw=black!85},
    trEdge/.style={line width=1.5pt,line cap=round,draw=trTeal},
    trGuide/.style={line width=.43pt,draw=black!32,dash pattern=on 2.1pt off 2.1pt},
    trCut/.style={line width=.9pt,draw=trRust,line cap=round}]
\definecolor{trTeal}{RGB}{0,103,96}
\definecolor{trRust}{RGB}{165,64,23}
\path[use as bounding box] (0,0) rectangle (448,109);
\draw[black!23,line width=.5pt] (224,5)--(224,105);
\node at (106,99) {(a) Keep $uv$ at cost $3y$};
\node at (342,99) {(b) Delete $uv$ at cost $x$};
\foreach \offset/\uend in {0/156,236/56}{
  \begin{scope}[shift={(\offset,0)}]
    \draw[trGuide] (50,13)--(50,81) (162,13)--(162,81);
    \draw[trBase] (15,77)--(50,77) (162,77)--(197,77);
    \node[anchor=east] at (10,77) {$a$};
    \node[anchor=west] at (202,77) {$b$};
    \foreach \x/\i in {71/1,101/2,131/3}{
      \ifnum\offset=0\relax
        \fill[trRust!16] (\x-8,20) rectangle (\x+8,58);
      \fi
      \draw[trBase] (\x-8,20)--(\x+8,20);
      \node at (\x,8) {$z_{\i}$};}
    \draw[trCut] (86,13)--(86,81);
    \draw[trEdge] (28,58)--(\uend,58) (146,41)--(184,41);
    \node[trTeal,anchor=east] at (23,58) {$u$};
    \node[trTeal,anchor=west] at (189,41) {$v$};
  \end{scope}}
\end{tikzpicture}
\figcap{Two ways to accommodate the three outside intervals between $a$ and $b$. Keeping $uv$ requires three additions (shaded in (a)), at cost $3y$. Deleting $uv$ costs $x$ and avoids those additions in (b). Only the right endpoint of $u$ moves.}
\label{fig:trade}
\end{figure}

In the two arrangements shown in the figure, keeping $uv$ costs $3y$, while deleting it costs $x$. The preferred choice therefore depends on the relative costs of the two operations. A replacement based only on the common external neighborhood could destroy one of these choices.

\medskip\noindent\emph{Capturing the trade-off by a minimum cut.}
We model the choice locally by taking two maximal cliques as the left and right boundaries of a region in the clique path. We keep the vertices that already span the region from outside fixed. The \emph{local vertices} are the remaining vertices whose intervals meet the region, including its two boundary cliques. As illustrated by the vertical line in \fig{fig:trade}, we divide their intervals into three sets: those lying to the left of a separating point, those covering that point, and those lying to its right. Denote the sets by $L$, $Q$, and $R$, respectively. The local vertices belonging to the left boundary must be in $L\cup Q$, and those belonging to the right boundary must be in $R\cup Q$. We call the vertices in $Q$ \emph{bridges}, since their intervals can be extended to connect the two boundaries.

An input edge with one endpoint in $L$ and the other in $R$ must be deleted, at cost $x$. Extending a bridge may instead require new intersections with intervals of outside vertices. To see why we can assign a common cost to each bridge, take a solution and choose the separating point so that it meets as few local intervals as possible. If it meets $q$ local intervals, every outside interval lying strictly between the boundaries and having no input neighbor among the local vertices must intersect at least $q$ local intervals, though these need not be the same $q$ intervals. These intersections correspond to added edges. If $r$ of these outside intervals remain fixed during reconstruction, the solution has therefore paid enough to extend $q$ bridges across the region, each meeting all $r$ of them. We can charge a common bridge cost $d=ry$. If no bridge is needed in the solution, assigning a bridge cost of $k+1$ instead forbids bridges within budget.

For any fixed pair of deletion and bridge costs $x,d$, we are led to the following abstract cut problem. A \emph{cut} is a partition of the local vertices into $L,Q,R$ satisfying the boundary constraints above. We seek a cut that minimizes
\[
       x|E_G(L,R)|+d|Q|,
\]
where $E_G(L,R)$ denotes the set of input edges with one endpoint in $L$ and one in $R$. The first term is the cost of deleting edges between the two sides, and the second is the cost of extending the bridges. This objective can be minimized in polynomial time by a directed minimum $s$--$t$ cut, which separates a source $s$ from a sink $t$ while minimizing the capacity of arcs directed from the source side to the sink side. Split each local vertex into an input and an output copy, with an arc of capacity $d$ from input to output and an infinite-capacity reverse arc. Placing both copies on the source side represents $L$, both on the sink side represents $R$, and only the input on the source side represents a bridge in $Q$. Each input edge gives two arcs of capacity $x$, from each output to the other input, so an edge contributes $x$ exactly when it joins $L$ to $R$. The boundary constraints are enforced by fixing the input copies of the left boundary on the source side and the output copies of the right boundary on the sink side. The cut captures the relevant part of the original editing cost, rather than the cost of the entire solution.

\medskip\noindent\emph{Preserving minimum cut values up to $k$.}
Even for fixed $x,y$, the bridge cost $d$ depends on the unknown solution. Furthermore, the order of the intervals in a solution may differ from their order in the input clique path. Within a long run, we reserve a small block of cliques near each end and subdivide its interior into regions throughout which the vertices reaching from the outer boundaries remain the same. For each sufficiently long region, we choose $O(k)$ disjoint quadruples of cliques: an inner pair delimiting the cut region and a wider outer pair providing room to realize the cut by intervals. Each chosen clique has a starting and an ending witness outside the fixed spanning set, both with the same neighborhood in $X$. These witnesses help us locate the chosen cliques in a solution even when the order of the intervals has changed. Since only a bounded number of the chosen cliques can be affected by edits, at least one group of four cliques can still be located in any solution. The algorithm need not know in advance which group will be used.

For every chosen inner pair and every pair of positive integer values $x,d\in\{1,\ldots,k+1\}$, compute a minimum cut. Values larger than $k+1$ are equivalent to $k+1$ for cuts of cost at most $k$. The case $d=0$ needs no marking, since putting every local vertex in $Q$ gives a cut of cost zero. For each computed cut of cost at most $k$, mark the bridge vertices and both endpoints of every input edge crossing between the two sides. At most $2k$ vertices are marked for each such cut. Take the union of the marks from all choices of boundary cliques and costs.

When we exclude the marked vertices and those in the reserved boundary cliques, every remaining connected component lies strictly between the chosen boundaries. All vertices of these components have the same neighbors in $X$, and every other external neighbor belongs to the vertices set aside. Moreover, each such component lies wholly on one side of every selected cut of cost at most $k$: it has no bridge vertex and no endpoint of an edge crossing between the sides. Among the vertices participating in the cut, the component also has no external neighbor on the opposite side. This motivates the following reduction.

\overviewrule{3} Group the remaining connected components by their external neighborhoods in $G$. If a group contains more than $k+1$ vertices in total, replace the entire group by a clique of $k+1$ vertices, giving every new vertex exactly the common external neighbors of the original components.

The replacement preserves the interval graph $G-X$: give each new vertex a copy of the union of the intervals of any one removed component. This union is an interval by connectivity and has exactly the desired neighbors outside the removed group. To preserve a selected low-cost cut, place the new clique on the side occupied by one of the original components, which introduces neither a crossing edge nor a bridge. Conversely, in a cut of cost at most $k$ after the replacement, the common external neighborhood among the vertices participating in the cut cannot meet both sides if the deletion and bridge costs are positive integers. Otherwise, each of the $k+1$ new vertices must be a bridge or be incident with a crossing edge. This would cost at least $k+1$. We can thus put all the original components on the side containing the nonbridge neighbors of the replacement clique, without increasing the cut cost. Since the marking was performed for all relevant costs and boundary choices, the same replacement works simultaneously for all of them.

Preserving the abstract cuts is only part of the safety proof. We must also turn a new cut into a valid interval arrangement. Placing intervals according to a new cut can create unwanted intersections, even if its cut cost is no larger than the original one. Our proof first realizes the cut while temporarily allowing some extra intersections within the affected region. It then changes the order of endpoints to eliminate these extra intersections. Unlike the corresponding exchange argument for \prob{Interval Completion}~\cite{SBX26}, we may also restore previously deleted input edges to compensate for other deletions. All deletions have the same cost $x$ and all additions have the same cost $y$, so this exchange can be carried out without increasing the total editing cost. The wider pair of boundary cliques controls how the reconstructed part meets the rest of the representation.

\medskip\noindent\emph{Bounding the number of vertices in a piece.}
We now count the regions and the vertices they contain. A vertex extending from the outer boundaries has at most one endpoint in the interior, and vertices with identical closed neighborhoods occupy identical clique positions. The two relevant outer cliques contain only $O(k^5)$ distinct closed neighborhoods by the clique-size argument. The interior therefore splits into $O(k^5)$ regions.

In each region, the two short blocks of reserved cliques at its ends have only $O(k^5)$ distinct closed neighborhoods in total. Indeed, the two extremes of each short block have only $O(k^5)$ distinct closed neighborhoods; any remaining interval lies inside the block, where there are just $O(k^2)$ possible pairs of start and end positions and all such vertices have the same neighborhood in $X$. The marking for the cuts adds at most $O(k^4)$ vertices, since there are $O(k)$ choices of boundary pairs, $O(k^2)$ choices of costs, and at most $2k$ marks per cut. Thus the vertices set aside in the region have only $O(k^5)$ distinct closed neighborhoods. Each occurs at most $k+1$ times by \RR{1}, so there are $O(k^6)$ vertices set aside.

All remaining components agree on their neighbors in $X$. By the same counting principle used for the movable runs, their external neighborhoods among the vertices set aside have only $O(k^5)$ distinct values. Once \RR{3} stops, each group contains at most $k+1$ vertices. This gives $O(k^6)$ distinct vertices per region, and hence $O(k^{11})$ distinct vertices per run. A piece consisting of a single maximal clique already satisfies this bound. Together with the partition into $O(k^6)$ pieces, this yields our second structural lemma.

\begin{lemma}\label{le:path}
Let $(G,k,x,y)$ be a yes-instance and let $X$ be a set of $O(k)$ vertices such that $G-X$ is an interval graph. If neither \RR{1} nor \RR{2} applies and \RR{3} does not apply with this $X$, then $G-X$ has a clique path partitioned into $O(k^6)$ pieces, each containing $O(k^{11})$ distinct vertices.
\end{lemma}

\paragraph{Combining the bounds.}
We now combine the two lemmas to obtain the kernel.

\phantomsection\label{proof:main}
\begin{proof}[Proof of \thm{th:main}]
If $k=0$, return the single-vertex graph $K_1$ if $G$ is an interval graph~\cite{BL76} and the chordless four-cycle $C_4$ otherwise. If $k\ge |V(G)|$, return $G$ itself, since its numbers of vertices and edges are already at most $k$ and $\binom{k}{2}$, respectively. Henceforth assume $1\le k<|V(G)|$.

Start with the working graph $H=G$. Apply \RR{1} and \RR{2} exhaustively to $H$. Use the $8$-approximation for \prob{Interval Vertex Deletion}~\cite{Cao16} to find a set $X$ such that $H-X$ is an interval graph. If $|X|>8k$, then by \obs{ob:modulator} there is no solution even at unit costs $(x,y)=(1,1)$. Otherwise, try \RR{3} with this $X$. After each successful replacement, start again with \RR{1} and \RR{2} and recompute $X$ before trying \RR{3} again. Each rule runs in deterministic polynomial time and each successful application strictly decreases the number of vertices. The entire process therefore takes polynomial time.

Suppose no rule applies and $(H,k,1,1)$ is a yes-instance. By \lem{le:path}, the clique path of $H-X$ can be partitioned into $O(k^6)$ pieces, each containing $O(k^{11})$ distinct vertices. Since these pieces cover all vertices of $H-X$, we obtain
\[
 |V(H)|\leq |X|+
 \underbrace{\quad O(k^6)\quad}_{\text{number of pieces}}
 \cdot
 \underbrace{\quad O(k^{11})\quad}_{\text{vertices per piece}}
 =O(k^{17}).
\]
To bound the number of edges, order the vertices of $H-X$ by the position of the last maximal clique containing them along the clique path, breaking ties arbitrarily. For any vertex, each of its later neighbors belongs to its last maximal clique: the two vertices share some clique, and the consecutive-clique property ensures that the later neighbor remains present in the last clique of the earlier vertex. By \lem{le:width}, each such clique has $O(k^6)$ vertices. Counting the edges to $X$ as well, we obtain
\[
 |E(H)|\leq \bigl(O(k^6)+8k\bigr)|V(H)|=O(k^{23}).
\]

The bounds above have explicit constants, as established in the proofs of the two structural lemmas. If either bound is exceeded, or the approximation certifies a no-instance, then $(H,k,1,1)$ is a no-instance. Since $x,y\geq 1$, every yes-instance for any admissible costs must also be a yes-instance at unit costs. Thus we can reject simultaneously for all costs by returning $k+1$ disjoint copies of $C_4$. Each copy requires an edit among its own vertices in any interval graph. Otherwise, return $G'=H$.

Each rule transfers a solution of cost at most $k$ in either direction without increasing its cost. Consequently, for all positive integers $x,y$, the two optima agree whenever either is at most $k$. All choices of the algorithm use only $G$ and $k$, as claimed.
\end{proof}

The detailed proofs of the safety of the first two rules and the clique-size bound are given in \sect{sec:width}. The construction of the clique-path partition, the safety of the third rule, and the bound on vertices per piece are established in \sect{sec:path}.

\section{Preliminaries}\label{sec:basics}

\subsection{Graph notation and solutions}\label{sec:safe}

All graphs are simple and undirected. We write $N_G(v)$ and $N_G[v]$ for the open and closed neighborhoods of $v$. For $S\subseteq V(G)$, let $G[S]$ denote the subgraph induced by $S$ and write $G-S=G[V(G)\setminus S]$. The \emph{external neighborhood} $N_G(S)$ consists of all vertices outside $S$ that have a neighbor in $S$. We write $\nu(S)=|\{N_G[v]:v\in S\}|$ for the number of distinct closed neighborhoods of vertices in $S$.

A \emph{solution} to $(G,k,x,y)$ is an interval graph $H$ on $V(G)$ obtained from $G$ by edits of total cost at most $k$. Capping $x$ and $y$ at $k+1$ leaves the set of solutions unchanged.

An edit \emph{touches} its two endpoints. Since $x,y\ge 1$, at most $2k$ vertices are touched. If $u$ is untouched, then $N_H(u)=N_G(u)$.

Our reduction rules construct $G'$ from $G$ and $k$ alone. A rule is \emph{safe} if, for all positive integers $x,y$, every solution to $(G,k,x,y)$ can be transformed into a solution to $(G',k,x,y)$ of no greater cost, and conversely. The transformation may depend on $x,y$ and the given solution.

\subsection{Clique paths and interval models}\label{sec:blocks}

A \emph{clique path} of an interval graph $I$ is an ordering $M_1,\ldots,M_q$ of its distinct maximal cliques in which the cliques containing any given vertex occur consecutively. Such an ordering can be found in polynomial time~\cite{FG65,BL76}. We call each position a \emph{column} and identify it with its vertex set.\par

A \emph{block} $B=[i,j]$ consists of the consecutive columns $M_i,\ldots,M_j$, where $i\le j$. Its vertex set is $\adj{B}=\bigcup_{t=i}^j M_t$.

A \emph{splice} replaces a block in one sequence of columns by a copy of a block from another. The two blocks may differ in length, and the resulting columns need not all be maximal cliques.

An \emph{interval model} of $I$ is a sequence of columns in which each vertex occupies a nonempty block and two distinct vertices are adjacent in $I$ exactly when they share a column. At each end of a splice, we must ensure that the occurrences of each vertex remain consecutive. For example, if $v$ occurs immediately to the left of the inserted block and also somewhere inside it, then $v$ must occur in the first column of the block.

Write $P_v=[\ell(v),r(v)]$ for the block occupied by $v$, from its first column to its last. The corresponding closed intervals represent $I$. Since pairwise intersecting intervals have a common point, the vertices of any clique share a column. Keeping one column per distinct maximal clique gives a clique path.

\begin{proposition}\label{pr:blocks}
Let $B,B'$ be blocks of an interval model of $I$.
\begin{enumerate}
\item Restricting the model to $B$ gives an interval model of $I[\adj{B}]$.
\item For every vertex $u$, $\adj{P_u}=N_I[u]$. For adjacent vertices $u,w$,
\[
 \adj{P_u\cap P_w}=N_I[u]\cap N_I[w],\qquad
 \adj{P_u\cup P_w}=N_I[u]\cup N_I[w].
\]
\item If the model is a clique path, then
\[
 B\subseteq B' \quad\Longleftrightarrow\quad \adj{B}\subseteq\adj{B'}.
\]
\end{enumerate}
\end{proposition}
\begin{proof}
\begin{enumerate}
\item Restriction creates no new adjacency. If $u,w\in\adj{B}$ are adjacent, then $P_u,P_w$ and $B$ intersect pairwise and hence share a column. Thus $u$ and $w$ remain adjacent.
\item The vertices occurring in $P_u$ are $u$ and its neighbors. Since $P_u$ and $P_w$ intersect, any block meeting both meets their intersection. A block meets their union exactly when it meets at least one of them.
\item The forward implication is immediate. Suppose $\adj{B}\subseteq\adj{B'}$ and a column of $B$ lies to the left of $B'$. Each of its vertices also occurs in $B'$ and hence in the first column of $B'$. This contradicts the fact that the two columns are distinct maximal cliques. The case to the right is symmetric.\qedhere
\end{enumerate}
\end{proof}

By \prp[(b) and (c)]{pr:blocks}, in any clique path of $I$,
\[
 N_I[u]\subseteq N_I[w]\quad\Longleftrightarrow\quad P_u\subseteq P_w.
\]
In particular, vertices with equal closed neighborhoods occupy identical blocks.

\section{Reducing Large Cliques}\label{sec:width}

We prove \lem{le:width} and the safety of \RR{1} and \RR{2}. \sect{sec:frame} presents both rules and proves the safety of \RR{1}. \sect{sec:cliquesize} establishes the $O(k^6)$ bound on clique size in a yes-instance to which neither rule applies. To prove the safety of \RR{2}, we give sufficient conditions for restoring a vertex by two splices in \sect{sec:copy} and verify them in \sect{sec:parallel}.

\subsection{The Reduction Rules}\label{sec:frame}

Both rules remove a vertex $v$. Any solution of $G$ restricts to a solution of $G-v$. To prove safety for all $x,y$, it suffices to restore $v$ in any solution of $G-v$ using a subset of its edits. This increases neither the number of deletions nor the number of additions.

\formalrule{1} If at least $k+2$ vertices have the same closed neighborhood, remove any one of them.

\begin{proof}[Safety of \RR{1}]
Let $S$ consist of the vertices with this closed neighborhood. They form a clique, and at least $k+1$ remain after removing $v$. In a solution of $G-v$, at most $k$ of them are incident with an edit between the clique and the rest of the graph. Choose a vertex $u$ among the others. Giving every vertex of $S$ the interval of $u$ restores all original adjacencies incident with $S$ and leaves the rest of the solution unchanged.
\end{proof}

Even when \RR{1} no longer applies, a clique can have arbitrarily many vertices with pairwise distinct closed neighborhoods. In \RR{2} we seek a vertex $v$ that we can restore by the two splices in \fig{fig:overviewsplice}. Its interval should span the inner block and lie inside the outer block. This suggests looking for a sequence of pairwise intersecting intervals in which each interval contains the intersection of the first and last intervals and lies in their union.

To find such a sequence without knowing a solution, we try each ordered pair of adjacent vertices $a,b$ as its first and last vertices.

\begin{localdef}
Write $Z_u=N_G[u]$. For an ordered pair of adjacent vertices $a,b$, let
\[
 U_{ab}=Z_a\cup Z_b,\qquad C_{ab}=Z_a\cap Z_b,\qquad
 F_{ab}=G[U_{ab}]+\binom{C_{ab}}{2}.
\]
We call the edges used to complete $C_{ab}$ in $F_{ab}$ \emph{temporary edges}. A \emph{local model} for $(a,b)$ is a clique path of $F_{ab}$. Its \emph{center} $C_{ab}$ is the unique maximal clique containing both $a$ and $b$. A vertex $u\in C_{ab}$ is a \emph{candidate} if $N_{F_{ab}}[u]=Z_u$, or equivalently, if
\[
 C_{ab}\subseteq Z_u\subseteq U_{ab}.
\]
\end{localdef}

Suppose that $a$ and $b$ are untouched in a solution $H$ of $G$. By \prp[(b)]{pr:blocks}, the intersection and union of their blocks have vertex sets $C_{ab}$ and $U_{ab}$, respectively. Both sets can thus be read directly from $G$. Contracting the overlap to a point makes $C_{ab}$ a clique and preserves all other adjacencies of $H$ (\fig{fig:central}).

\begin{figure}[!htb]
\hypertarget{view-fig:central}{}
\centering
\begin{tikzpicture}[x=.97cm,y=.64cm,every node/.style={inner sep=1pt}]
\foreach \off/\name in {0/{(a) Before contraction},8.2/{(b) After contraction}}{
  \begin{scope}[shift={(\off,0)}]
  \node[panel] at (-.20,5.64) {\name};
  \foreach \i/\j in {a/4.68,b/3.89,p/3.10,q/2.31,v/1.52,z/.73}{
      \node[anchor=east] at (.28,\j) {$\i$};}
  \end{scope}}
\fill[ink!9] (2.64,.34) rectangle (5.03,5.07);
\draw[cut] (2.64,.34)--(2.64,5.06) (5.03,.34)--(5.03,5.06);
\draw[iv,ink] (.56,4.68)--(5.03,4.68) (2.64,3.89)--(7.13,3.89);
\draw[iv,rust] (1.91,3.10)--(3.27,3.10) (4.36,2.31)--(5.75,2.31);
\draw[iv,sea] (1.77,1.52)--(6.22,1.52);
\draw[iv] (.70,.73)--(1.47,.73);
\draw[black!25] (7.60,.28)--(7.60,5.92);
\begin{scope}[shift={(8.2,0)}]
\fill[ink!10] (3.52,.31) rectangle (4.19,5.11);
\draw[cut] (3.85,.31)--(3.85,5.11);
\draw[iv,ink] (.56,4.68)--(3.85,4.68) (3.85,3.89)--(7.13,3.89);
\draw[iv,rust] (2.37,3.10)--(3.85,3.10) (3.85,2.31)--(5.21,2.31);
\fill[rust] (3.85,3.10) circle (2pt) (3.85,2.31) circle (2pt);
\draw[iv,sea] (2.19,1.52)--(5.91,1.52);
\draw[iv] (.72,.73)--(1.73,.73);
\node[below,text=ink] at (3.85,.27) {$C_{ab}$};
\end{scope}
\end{tikzpicture}
\figcap{Contracting the shaded overlap adds $pq$. Here $v$ is a candidate, $p$ and $q$ gain a neighbor, and $z$ retains its neighborhood but lies outside the center.}
\label{fig:central}
\end{figure}

\begin{localdef}
A sequence of $d+1$ distinct candidates in a local model has $d$ \emph{steps}. We identify each vertex with its position $i$ and write $\mathcal T_i$ for its block.
\begin{enumerate}[leftmargin=1.76em]
\item The sequence is \emph{increasing} if the first columns of the blocks increase strictly, as do their last columns.
\item It is \emph{nested} if $Z_1\supsetneq\cdots\supsetneq Z_{d+1}$, or equivalently, if $\mathcal T_1\supsetneq\cdots\supsetneq\mathcal T_{d+1}$, by \prp[(b) and (c)]{pr:blocks}.
\end{enumerate}
\end{localdef}

Set $\rho=10(k+1)$ and $g=4\rho$. We seek an increasing sequence of $g$ steps or a nested sequence of $g^2$ steps. Divide the latter into $g$ consecutive \emph{parts} of $g$ steps each, with successive parts sharing one vertex.

\begin{lemma}\label{le:sequence}
Let $a,b$ be adjacent vertices of $G$. If $u,v,t$ occur in this order in an increasing or nested sequence of candidates in a local model for $(a,b)$, then
\[
 C_{ab}\subseteq Z_u\cap Z_t\subseteq Z_v\subseteq Z_u\cup Z_t.
\]
For either type and any $d\geq 1$, we can decide in deterministic polynomial time whether some local model admits a sequence of that type from $a$ to $b$ with $d$ steps. If so, we can find both the sequence and the model.
\end{lemma}
\begin{proof}
The block of every candidate contains the center. In both types of sequence, each endpoint of $\mathcal T_v$ lies between the corresponding endpoints of $\mathcal T_u$ and $\mathcal T_t$. Hence
\[
 \mathcal T_u\cap\mathcal T_t\subseteq\mathcal T_v
 \subseteq\mathcal T_u\cup\mathcal T_t.
\]
The claimed inclusions follow from \prp[(b)]{pr:blocks}, since candidates retain their closed neighborhoods.

We first check whether $F_{ab}$ is an interval graph. If not, no local model exists. Otherwise it suffices to try both orientations of one clique path. The nested order is fixed by neighborhood inclusion. Suppose an increasing sequence from $a$ to $b$ exists in some local model. Its members have pairwise incomparable closed neighborhoods. By \prp[(b) and (c)]{pr:blocks}, in any clique path their blocks have distinct first columns, and whichever starts earlier also ends earlier.

All these blocks contain the center, so the union of any two is a block. For each member $u$, the inclusion $Z_u\subseteq Z_a\cup Z_b$ and \prp[(c)]{pr:blocks} give $\mathcal T_u\subseteq\mathcal T_a\cup\mathcal T_b$. Thus $a,b$ are the two ends. Orient the path with $a$ first. The blocks $\mathcal T_a\cup\mathcal T_u$ now have a common left endpoint, and each ends with $u$. \prp[(b) and (c)]{pr:blocks} therefore give, for any two members $u,t$,
\[
 u\ \text{precedes}\ t\quad\Longleftrightarrow\quad
 Z_a\cup Z_u\subsetneq Z_a\cup Z_t.
\]
Thus the closed neighborhoods determine the order up to reversal. The inclusions in the lemma let us apply the same argument to any subsequence with its own two ends.

For each orientation, construct a directed graph on the candidates. For increasing sequences we draw an arc from $u$ to $t$ if both endpoints of $\mathcal T_u$ precede the corresponding endpoints of $\mathcal T_t$. For nested sequences we draw the arc if $Z_u\supsetneq Z_t$. The graph is acyclic, so we can find a longest path from $a$ to $b$ in polynomial time. If no such path exists or its length is less than $d$, this orientation admits no sequence of $d$ steps. Otherwise, by transitivity, we may keep both ends and any $d-1$ internal vertices in order.
\end{proof}

\RR{2} selects $v$ using only $G$ and $k$. A long sequence allows us to choose $u$ and $t$ later, on either side of $v$, once a solution of $G-v$ is given. By \lem{le:sequence}, the inner block $\mathcal T_u\cap\mathcal T_t$ contains the endpoints of every temporary edge and only vertices in $Z_v$. The outer block $\mathcal T_u\cup\mathcal T_t$ covers $Z_v$.

In an increasing sequence both ends move at each step. Nested blocks can all end in the same column. In that case, moving farther along the sequence gives us no more room on the right. We therefore test whether we can use a common right endpoint for both splices, reversing the path if necessary.

For each part $[i,j]$, we repeat the construction in $G$ with $i,j$ in place of $a,b$. Since $Z_j\subsetneq Z_i$, we obtain $F_{ij}$ by making $Z_j$ a clique in $G[Z_i]$. Each member $u$ of the part satisfies $Z_j\subseteq Z_u\subseteq Z_i$, so it remains a candidate. We can therefore choose a new clique path of $F_{ij}$ without changing the nested order. We seek one with $Z_j$ last, so that all these blocks end together.

Neighbors outside $Z_i$ can force vertices into the first column. In \fig{fig:endtest}, $p$ lies to the left of $j$. If $r$ lay to the right of $i$, then $w$ would have to cross $j$ to meet both $p$ and $r$, forcing it to meet $q$. Thus $w$ must reach the left end of $i$. We use $G$ to detect this constraint, since completing $Z_j$ adds $wq$.

\begin{figure}[!htb]
\hypertarget{view-fig:endtest}{}
\centering
\begin{tikzpicture}[x=1pt,y=1pt,every node/.style={inner sep=0pt,font=\normalsize}]
\draw[cut] (61,9)--(61,93) (337,9)--(337,93);
\fill[sea!10] (108,11) rectangle (148,49);
\fill[rust!11] (257,11) rectangle (297,49);
\foreach \n/\l/\r/\h in {i/61/337/87,j/191/337/67,p/108/148/47,q/257/297/47}{
  \draw[iv,ink] (\l,\h)--(\r,\h);
  \node[anchor=east] at (\l-5,\h) {$\n$};}
\draw[iv,rulegray] (9,47)--(43,47);
\node[above=2pt,text=rulegray] at (26,47) {$r$};
\draw[iv,sea,line width=1.55pt] (26,19)--(222,19);
\node[above=2pt,text=sea] at (190,19) {$w$};
\draw[iv,rust,densely dashed,-{Stealth[length=5pt]}] (222,19)--(363,19);
\end{tikzpicture}
\figcap{In $G$, $w$ meets $r\notin Z_i$ and $p\in Z_i\setminus Z_j$ but misses $q\in Z_j$. The dashed extension would create the unwanted edge $wq$.}
\label{fig:endtest}
\end{figure}

\begin{localdef}
For a part $[i,j]$ of a nested sequence, let $D(i,j)=Z_i\setminus Z_j$ and
\[
 L_{ij}=\{w\in Z_i :
    Z_w\setminus Z_i\ne\varnothing,\quad
    Z_w\cap D(i,j)\ne\varnothing,\quad
    Z_j\setminus Z_w\ne\varnothing\}.
\]
The part \emph{passes the endpoint test} if $F_{ij}$ has a clique path whose first column contains $L_{ij}$ and whose last column is $Z_j$.
\end{localdef}

\begin{lemma}\label{le:endpoints}
In deterministic polynomial time we can decide whether a part $[i,j]$ passes the endpoint test and, if so, construct a clique path of $F_{ij}$ satisfying both end conditions.
\end{lemma}
\begin{proof}
Add two nonadjacent vertices $\alpha,\beta$ to $F_{ij}$ with neighborhoods $L_{ij}$ and $\{j\}$, respectively. We prove that the part passes if and only if the resulting graph $F_{ij}^+$ is an interval graph.

If the part passes, prepend $L_{ij}\cup\{\alpha\}$ and append $\{j,\beta\}$ to a witnessing clique path. All occurrences remain consecutive and no new edge joins two original vertices. This gives an interval model of $F_{ij}^+$.

Conversely, take a clique path of $F_{ij}^+$. Every maximal clique of $F_{ij}$ contains $i$, which is adjacent to all other vertices of $F_{ij}$. The first and third conditions defining $L_{ij}$ exclude $i$ and $j$, respectively. Neither new vertex is adjacent to $i$, so the columns containing $i$ are exactly the maximal cliques of $F_{ij}$. They form a consecutive block $B$ that is a clique path of $F_{ij}$.

Orient the path so that $\beta$ lies to the right of $B$. Then $j$ must reach the last column of $B$ to meet $\beta$. Since $N_{F_{ij}}[j]=Z_j$ is a clique, this column is $Z_j$.

If $L_{ij}=\varnothing$, the first-column condition is automatic. Otherwise $\alpha$ must lie to the left of $B$. If both lay to the right, their blocks would be disjoint. Take a neighbor of the farther vertex. Its interval runs from $B$ across the nearer block, making it a neighbor of both new vertices. This contradicts $L_{ij}\cap\{j\}=\varnothing$. Thus every vertex in $L_{ij}$ reaches the first column of $B$ to meet $\alpha$.

Both recognition and the construction of the clique path take polynomial time.
\end{proof}

If a part $[i,j]$ passes, the inner and outer blocks in the witnessing local model both end at $Z_j$. We therefore need room only on the left. Choosing the middle vertex of this part leaves $g/2$ \emph{steps} on each side for locating the left endpoints.\par If no part passes, we need room at both ends. Choosing the middle vertex $v$ of the whole sequence leaves $g/2$ \emph{parts} on each side. In any solution of $G-v$, we can then find a part on each side of $v$ whose first block extends strictly beyond its last at both ends. We prove this in \sect{sec:parallel}.

\formalrule{2} For each ordered pair of adjacent vertices $a,b$ with $F_{ab}$ an interval graph, look for a candidate sequence from $a$ to $b$ in a local model for $(a,b)$. Try (a) before (b), break ties by input order and stop after one deletion.
\begin{enumerate}
\item For an increasing sequence of $g$ steps, remove its middle vertex.
\item For a nested sequence of $g^2$ steps, test its $g$ parts in order. If any part passes, remove the middle vertex of the first such part. If none passes, remove the middle vertex of the whole sequence.
\end{enumerate}
\subsection{Bounding the Size of a Clique}\label{sec:cliquesize}

If \RR{1} does not apply, each closed neighborhood occurs at most $k+1$ times. We use \RR{2} to bound the number of distinct closed neighborhoods in a clique. A strict inclusion chain suggests a nested sequence, and pairwise incomparable neighborhoods suggest an increasing sequence.

To apply \RR{2}, we need to realize the sequence in a local model of $G$. Consider two possible ends $a,b$ of the sequence, both untouched in a solution $H$. Their neighborhoods are unchanged, but edges among their neighbors may differ in $G$ and $H$. \RR{2} completes $C_{ab}$ in $G[U_{ab}]$, whereas the contraction in \fig{fig:central} completes it in $H[U_{ab}]$. The two completions agree if $a,b$ have the same neighbors among the touched vertices. Indeed, every touched vertex in $U_{ab}$ then belongs to $C_{ab}$, so completing $C_{ab}$ eliminates all differences between the two induced graphs.

\begin{lemma}\label{le:neighborhoods}
Let $H$ be a solution of $(G,k,x,y)$ and let $T$ consist of the vertices touched by its edits. Let $S$ be a clique of $G-T$ whose vertices have the same neighbors in $T$. If \RR{2} does not apply to $G$, then $\nu(S)=|\{Z_u:u\in S\}|\le g^3$.
\end{lemma}

\begin{proof}
We first show that a local model exists for every pair of distinct vertices in $S$. Fix a clique path of $H$ and write $\mathcal H_u$ for the block of $u$. Each $u\in S$ is untouched, so $N_H[u]=Z_u$. For distinct $a,b\in S$, the hypothesis gives $T\cap U_{ab}\subseteq C_{ab}$. Thus all edits within $U_{ab}$ are confined to $C_{ab}$, and
\[
 F_{ab}=G[U_{ab}]+\binom{C_{ab}}{2}
       =H[U_{ab}]+\binom{C_{ab}}{2}.
\]
Restrict the solution to $\mathcal H_a\cup\mathcal H_b$ and contract $\mathcal H_a\cap\mathcal H_b$ to one column as in \fig{fig:central}. By \prp[(a) and (b)]{pr:blocks}, this gives an interval model of $F_{ab}$. Keeping one column per maximal clique gives a local model for $(a,b)$.

Take one representative of each distinct closed neighborhood in $S$. Suppose $g^2+1$ of these neighborhoods form a strict inclusion chain. Order their representatives from largest to smallest neighborhood, with $a$ first and $b$ last. Every member $u$ satisfies $C_{ab}=Z_b\subseteq Z_u\subseteq Z_a=U_{ab}$. Hence the representatives form a nested sequence of candidates with $g^2$ steps.

Suppose instead that $g+1$ representatives have pairwise incomparable closed neighborhoods. Sorting their blocks in $H$ by first column also sorts them by last column, both strictly. Let $a,b$ be the first and last representatives. For each member $u$,
\[
 \mathcal H_a\cap\mathcal H_b\subseteq\mathcal H_u
 \subseteq\mathcal H_a\cup\mathcal H_b.
\]
By \prp[(b)]{pr:blocks}, $C_{ab}\subseteq Z_u\subseteq U_{ab}$, so all these representatives are candidates.

We must still check that $a,b$ can serve as the two ends in a local model. Take a clique path of $F_{ab}$. These $g+1$ candidates retain their closed neighborhoods, so their blocks are still pairwise incomparable. The blocks of $a,b$ overlap and their union has vertex set $U_{ab}$. By \prp[(c)]{pr:blocks}, this union is the entire path. Thus one of the two blocks contains the first column and the other the last. Orient the path with $a$ first. Sorting the $g+1$ blocks by first column now gives an increasing sequence of $g$ steps from $a$ to $b$.

By \lem{le:sequence}, either sequence would make \RR{2} applicable. The endpoint test only determines which vertex to remove in the nested case. Thus no strict inclusion chain has more than $g^2$ members, and no family of pairwise incomparable neighborhoods has more than $g$.

For each distinct closed neighborhood $A$ in $S$, take a longest chain $A_1\supsetneq\cdots\supsetneq A_r=A$ of such neighborhoods and assign $A$ rank $r$. Neighborhoods of equal rank are incomparable, as otherwise one chain could be extended. There are at most $g^2$ ranks, each occurring at most $g$ times. Thus $\nu(S)\le g^3$.
\end{proof}

\begin{proof}[Proof of \lem{le:width}]
Fix a solution $H$ of $G$ and let $T$ be the set of touched vertices. Consider any clique $K$ of $G$. By \lem{le:neighborhoods}, each group of vertices in $K\setminus T$ with the same neighbors in $T$ contributes at most $g^3=O(k^3)$ distinct closed neighborhoods. To obtain the $O(k^5)$ bound, it suffices to partition $K\setminus T$ into $O(k^2)$ such groups.

Fix a clique path of $H$ and write $\mathcal H_u$ for the block of $u$. Suppose $u,w\in K\setminus T$ have different neighbors in $T$. By symmetry, we may assume that some $t\in T$ is adjacent to $u$ but not to $w$. Since $u,w$ are untouched, $\mathcal H_t$ meets $\mathcal H_u$ and misses $\mathcal H_w$. The blocks $\mathcal H_u$ and $\mathcal H_w$ overlap, so at least one endpoint of $\mathcal H_t$ lies in $\mathcal H_u\setminus\mathcal H_w$.

We therefore mark the first and last columns of each vertex in $T$. Vertices of $K\setminus T$ whose blocks cover the same marked columns must have the same neighbors in $T$, so we put them in one group. Since $|T|\le 2k$, at most $4k$ columns are marked. Each block covers a consecutive subsequence of the marked columns, determined by the first and last marked columns it covers. Including the empty subsequence gives at most $(4k+1)^2$ groups.

Put $h=g^5$. Counting the vertices of $K\cap T$ separately and using $g=40(k+1)$, we obtain
\[
 \nu(K)\le 2k+(4k+1)^2g^3\le h.
\]
Since \RR{1} does not apply, $|K|\le (k+1)h=O(k^6)$.
\end{proof}

\subsection{Restoring a Vertex by Two Splices}\label{sec:copy}

Having proved the clique bound in \lem{le:width}, we turn to the safety of \RR{2}.

\begin{lemma}\label{le:erase}
Let $v$ be the vertex chosen by \RR{2}. For every set of at most $k$ edits turning $G-v$ into an interval graph, a subset of these edits turns $G$ into an interval graph. We can find such a subset in polynomial time.
\end{lemma}

Let $H$ be any interval graph obtained by at most $k$ edits on $G-v$. The local model gives $v$ exactly its neighbors in $G$, but some of these neighbors may be joined by temporary edges absent from $H$. We first use a block from $H$ to remove these edges. We then copy a larger block containing $v$ and all its neighbors back into $H$. In \fig{fig:overviewsplice} the inner splice separated $p$ and $q$, and the outer splice restored $v$ without making it meet $z$.

\proofstep{The two splices.}
Consider the candidate sequence of \RR{2}. If a part passes the endpoint test, restrict the sequence to the first such part and use the local model in which it passes. Denote the ends of the resulting sequence by $a,b$.

Fix a clique path of $H$ and write $\mathcal H_w$ for the block of each old vertex $w\in V(G-v)$. An old vertex is \emph{intact} if no edit touches it.

\RR{2} fixes $v$ before $H$ is known. We may now use $H$ to locate the cuts. For now, let $u$ and $t$ be intact candidates preceding and following $v$, respectively. In both models, take the intersection of the blocks of $u,t$ as the inner block and their union as the outer block. By \prp[(b)]{pr:blocks} and \lem{le:sequence}, their vertex sets $S,R$ in the local model satisfy
\[
   C_{ab}\subseteq S=Z_u\cap Z_t\subseteq Z_v\subseteq R=Z_u\cup Z_t .
\]
In $H$, the vertices $u,t$ remain adjacent and their closed neighborhoods lose only $v$. Thus the corresponding blocks in $H$ have vertex sets $S\setminus\{v\}$ and $R\setminus\{v\}$.

The two splices are shown in \fig{fig:join}.
\begin{enumerate}
\item \emph{Into the local model.} Replace its inner block by the inner block of $H$ with $v$ added throughout. All temporary edges have both endpoints in $C_{ab}\subseteq S$ and none is incident with the candidate $v$. The copy therefore retains precisely those present in $H$. The interval of $v$ can span the copy without meeting a nonneighbor because $S\subseteq Z_v$.
\item \emph{Back into $H$.} Replace the outer block of $H$ by the outer block of the modified local model. Since $Z_v\subseteq R$, this copy contains $v$ and all its neighbors.
\end{enumerate}

\begingroup
\setlength{\intextsep}{\medskipamount}
\begin{figure}[H]
\centering
\hypertarget{view-fig:join}{}
\begin{tikzpicture}[x=1pt,y=1pt,every node/.style={font=\normalsize,inner sep=0pt},
   sol/.style={draw=sea!88!black,fill=sea!11,line width=.65pt},
   loc/.style={draw=ink,fill=ink!16,line width=.65pt},
   unused/.style={draw=black!27,fill=black!2,line width=.45pt},
   trans/.style={-{Stealth[length=4.4pt,width=4pt]},line width=.72pt}]
\path[use as bounding box] (0,-1) rectangle (438,132);
\node[anchor=west,font=\normalsize\bfseries] at (0,124) {The two splices};
\draw[sol] (232,120) rectangle ++(13,8);
\node[anchor=west] at (251,124) {From $H$};
\draw[loc] (307,120) rectangle ++(13,8);
\node[anchor=west] at (326,124) {From the local model};
\begin{scope}[shift={(29.13,0)},xscale=.93333]
\foreach \y/\name in {99/{Model of $H$},54/{Modified local model},9/{Restored solution}}{
  \node[anchor=east] at (85,\y) {\name};
  \draw[unused] (95,\y-9) rectangle (437,\y+9);
  \draw[sol] (203,\y-9) rectangle (329,\y+9);}
\foreach \y in {99,9}{
  \foreach \x in {95,383}{\draw[sol] (\x,\y-9) rectangle ++(54,18);}}
\foreach \y in {54,9}{
  \foreach \x in {149,329}{\draw[loc] (\x,\y-9) rectangle ++(54,18);}
  \node[text=sea!82!black] at (266,\y) {$S$};}
\node[text=sea!82!black] at (266,99) {$S\setminus\{v\}$};
\draw[trans,sea!85!black] (266,88)--(266,65);
\node[anchor=west,text=sea!85!black] at (273,77) {copy~and~add~$v$};
\draw[ink,line width=.6pt] (149,42)--(149,36)--(383,36)--(383,42);
\draw[trans,ink] (266,36)--(266,20);
\node[anchor=west,text=ink] at (273,27) {copy~the~outer~block~on~$R$};
\end{scope}
\end{tikzpicture}
\figcap{Copy the inner block from $H$, then return the modified outer block to $H$.}
\label{fig:join}
\end{figure}
\endgroup

An interval crossing a cut may now have a gap between the part we kept and the part we copied. We show how to avoid such gaps without introducing new edits.

\proofstep{Joining two blocks.}
We may use only a subset of the given edits, so every unedited pair must retain its status in $G$. This includes every pair containing $v$. We call an unedited edge \emph{required} and an unedited nonedge \emph{forbidden}. Each edited pair may either keep its status in $H$ or revert to its status in $G$.

Suppose a block with vertex set $Y$ is replaced by a different block on the same vertices. The two blocks can have quite different lengths. Say that a vertex \emph{enters} a block from a side if it occurs both in the block and beyond that end.

We have two ways of avoiding a mismatch. If a vertex has no required neighbor outside $Y$, we can trim its exterior portion. If it has no forbidden pair inside $Y$, we can extend it across the whole new block. We say that $w\in Y$ \emph{needs a match} if neither option is available, that is, if
\begin{equation}\label{eq:match}
  \text{$w$ has a required neighbor outside $Y$ and belongs to a forbidden pair inside $Y$.}
\end{equation}
We check~\eqnref{eq:match} over all of $V(G)$, including vertices absent from the current model. In particular, we never trim a vertex with a required neighbor outside $R$, even at the inner splice. A model need only respect requirements between vertices it contains.

\begin{proposition}\label{cl:substitute}
Let a block and its replacement both have vertex set $Y$. Suppose the current model respects the requirements for pairs with an endpoint outside $Y$, and the replacement respects them within $Y$. For each $w$ satisfying~\eqnref{eq:match}, assume that $w$ occurs in the first column of the replacement if it enters the original block from the left, and in the last column if it enters from the right. Then we can replace the block and trim or extend intervals to obtain a model respecting all requirements on its vertices.
\end{proposition}
\begin{proof}
For every $w\in Y$, trim its exterior occurrences if it has no required neighbor outside $Y$, and extend it throughout the new block if it has no forbidden pair inside $Y$. Each exterior portion retained for $w$ now joins the copy, either by extension or by the matching hypothesis. Thus each vertex occurs consecutively.

Trimming loses no required exterior contact, and extending creates no forbidden interior contact. No new contact with a vertex outside $Y$ is created. By \prp[(a)]{pr:blocks}, the new block after extension represents the induced graph on $Y$. Thus the requirements within $Y$ hold in the entire model.
\end{proof}

For the inner splice ($Y=S$), only temporary edges can violate a requirement in the local model, and all lie inside $S$. By \prp[(a)]{pr:blocks}, the copy represents $H[S\setminus\{v\}]$. Adding $v$ throughout satisfies the remaining requirements in $S$ since $S\subseteq Z_v$. Thus, once the inner ends match, the modified local model satisfies all requirements on $U_{ab}$.

For the outer splice ($Y=R$), the inner block still has vertex set $S$ and the intervals of vertices outside $S$ are unchanged. Thus the modified outer block still has vertex set $R$ and, by \prp[(a)]{pr:blocks}, satisfies the requirements within $R$. It replaces a block of $H$ on $R\setminus\{v\}$. Since $Z_v\subseteq R$, the interval of $v$ can lie entirely in the copy and needs no join. The proof of \prp{cl:substitute} applies unchanged to the old vertices.

\proofstep{Locating the ends.}
Once the ends match at both splices, we recover $v$ using only a subset of the given edits. For the inner splice, we match entries in the local model to the ends of the copy from $H$. For the outer splice, we match entries in $H$ to the ends of the modified outer block. The inner copy and the clique path of $H$ can be oriented independently.

The vertex $v$ itself never needs a match. It has no forbidden pair inside $S$ and no required neighbor outside $R$.

Let $Y=S$ or $Y=R$. In $H$, each old vertex $w$ needing a match for $Y$ enters the corresponding block from exactly one side. Indeed, its required neighbor outside $Y$ is present in $H$ and misses the block, forcing $w$ to enter. If $w$ spanned the block, it would meet every other vertex of $Y\setminus\{v\}$. It would also occur in the inner block, since the two blocks are nested. Thus $w\in S\subseteq Z_v$, so $wv$ is required. This leaves no forbidden pair for $w$ inside $Y$, contradicting~\eqnref{eq:match}.

To distinguish the two ends in both models, we use a pair of witnesses just outside the outer block and another pair just inside the inner block.

\begingroup
\setlength{\intextsep}{\medskipamount}
\begin{figure}[H]
\centering
\hypertarget{view-fig:joinb}{}
\begin{tikzpicture}[x=1pt,y=1pt,every node/.style={font=\normalsize,inner sep=0pt}]
\path[use as bounding box] (0,0) rectangle (438,113);
\node[anchor=west,font=\normalsize\bfseries] at (0,105) {The four witnesses in $H$};
\begin{scope}[shift={(29.13,0)},xscale=.93333]
\draw[ink,line width=.6pt] (149,82)--(149,87)--(383,87)--(383,82);
\node[fill=white,inner xsep=4pt,text=ink] at (266,87) {Outer block};
\fill[black!4] (149,61) rectangle (383,77);
\fill[black!8] (203,61) rectangle (329,77);
\foreach \x in {131,203,311,383}{\fill[rust!15] (\x,61) rectangle ++(18,16);}
\foreach \x in {95,113,...,419}{
   \draw[black!37,line width=.36pt] (\x,61) rectangle ++(18,16);}
\draw[ink,line width=.7pt] (149,61) rectangle (383,77);
\draw[sea,line width=.7pt] (203,61) rectangle (329,77);
\draw[sea,line width=.6pt] (203,57)--(203,52)--(329,52)--(329,57);
\node[fill=white,inner xsep=4pt,text=sea!88!black] at (266,52) {Inner block};
\foreach \x in {149,203,329,383}{\draw[cut] (\x,60)--(\x,13);}
\node[anchor=east] at (85,69) {Columns};
\draw[ink,line width=1.65pt,line cap=round] (122,37)--(266,37);
\node[anchor=east,text=ink] at (115,37) {$w$};
\foreach \l/\r/\endpt/\name in {104/140/140/{d_L},176/212/212/{e_L},320/356/320/{e_R},392/428/392/{d_R}}{
   \draw[rust,line width=1.45pt,line cap=round] (\l,20)--(\r,20);
   \fill[rust] (\endpt,20) circle (2.05pt);
   \node[text=rust] at ({(\l+\r)/2},6.6) {$\name$};}
\end{scope}
\end{tikzpicture}
\figcap{Extending the outer block by one column at each end gains $d_L,d_R$. Removing the first and last columns of the inner block loses $e_L,e_R$.}
\label{fig:joinb}
\end{figure}
\endgroup

In \fig{fig:joinb}, suppose all four witnesses are intact. The interval of $w$ meets $d_L$ outside $R$ and misses $e_R$ in $S$. For either block, trimming would lose the required edge $wd_L$ and extending would create the forbidden edge $we_R$. Thus $w$ satisfies~\eqnref{eq:match} for both $S$ and $R$.

\begin{proposition}\label{cl:four}
Let $u,v,t$ occur in this order in an increasing or nested sequence of candidates for $(a,b)$, with $u,t$ intact. Suppose we can enlarge the outer block of $H$ and shrink the inner block, strictly at both ends, keeping the inner block nonempty. If all vertices gained or lost are intact and lie in $U_{ab}\setminus C_{ab}$, we can orient the inner copy and the clique path of $H$ so that both splices meet the end conditions of \prp{cl:substitute}.
\end{proposition}
\begin{proof}
We keep the original cuts. Consecutive columns of a clique path are distinct maximal cliques, so some vertex $d_L$ ends just before the outer block and some vertex $d_R$ starts just after it. Similarly, we can choose $e_L$ ending in the first column of the inner block and $e_R$ starting in its last column.

We use the larger and smaller blocks only to find these witnesses. The enlargement gains $d_L,d_R$ and the shrinkage loses $e_L,e_R$, so all four are intact and lie in $U_{ab}\setminus C_{ab}$.

\proofstep{Inner block.}
Neither $e_L$ nor $e_R$ is incident with an edit or a temporary edge. Thus each has the same neighbors in $U_{ab}\setminus\{v\}$ in both models. Their intervals are disjoint in $H$, since the inner block has distinct first and last columns, and hence also in the local model. Orient the copy from $H$ so that their order agrees with the local model.

In $H$, a vertex $w$ needing a match for $S$ meets the witness interval at its entry end, even if $w$ itself is the witness. Meeting both would force it to span the block.

Suppose $w$ needs a match and enters the local inner block from the left. It meets the same single witness in both models. Since both witnesses meet the local inner block, $w$ cannot reach the right witness without meeting the left one. Thus it meets the left witness, and its copy reaches the first column. The right end is symmetric.

\proofstep{Outer block.}
After the inner splice, the modified local model satisfies every requirement on $U_{ab}$. The witnesses $d_L,d_R$ lie in $U_{ab}\setminus R$ and are intact. Hence each has exactly the same neighbors in $R\setminus\{v\}$ in the modified local model as in $H$.

If $w$ needs a match for $R$ and enters from the left in $H$, it meets $d_L$ and misses $d_R$ in both models. Since $d_L$ lies outside the modified outer block, $w$ must reach the end on that side. The same holds for right entries and $d_R$.

Choose a side needing a match, if any, and orient the clique path of $H$ to align it with its witness. If both sides need matches, each witness has a neighbor in $R\setminus\{v\}$ that misses the other. The witnesses must then lie on opposite sides of the modified outer block. On the same side their neighborhoods in $R$ would be nested, since reaching the farther witness entails reaching the nearer one. Thus the same orientation matches both sides. If no match is needed, either orientation works.
\end{proof}

It remains to choose $u,t$. In \sect{sec:parallel} we verify the hypotheses of \prp{cl:four} for increasing sequences and for nested sequences with no passing part. When a part passes, the two local blocks share their right endpoint and we check the end conditions of \prp{cl:substitute} directly.

\subsection{Choosing the Two Blocks}\label{sec:parallel}

We choose $u$ and $t$ on opposite sides of $v$. We use the first passing part if there is one, and the full sequence otherwise. To locate the cuts, we compare the blocks of $u,t$ with nearby blocks in $H$. We want comparisons in which every vertex gained or lost is intact.

The intact members of the sequence form a clique in $G-v$ and hence share a column in a clique path of $H$. Their closed neighborhoods in $H$ are $Z_i\setminus\{v\}$. Removing $v$ from every $Z_i$ preserves all inclusions and incomparabilities. Hence nested blocks remain nested. In an increasing sequence the intact members retain their order up to reversal. Indeed, if $p,q$ are the first and last intact members, the union of their blocks covers every intact block by \lem{le:sequence} and \prp[(c)]{pr:blocks}. Orienting the path with $p$ first, the sets $(Z_p\cup Z_i)\setminus\{v\}$ determine the order by inclusion, just as in the proof of \lem{le:sequence}.

As in \sect{sec:cliquesize}, mark the first and last columns of each touched vertex in $H$. We call a step or a part $[i,j]$ \emph{reliable} if all its members are intact and $\mathcal H_i,\mathcal H_j$ cover the same marked columns. In particular, a step or part containing $v$ is never reliable.

\begin{lemma}\label{cl:reliable}
Among the steps of the sequence, fewer than $\rho$ are unreliable. For a full nested sequence, fewer than $\rho$ of its $g$ parts are unreliable. If $[i,j]$ is reliable, every vertex of $Z_i\Del Z_j$ is intact.
\end{lemma}
\begin{proof}
Count either steps or parts. Each member occurs in at most two of them. Thus at most $4k+2$ contain $v$ or one of the at most $2k$ touched vertices.

Fix a column common to the intact candidates. To its left, coverage of a marked column depends only on the first column of each intact block. These first columns vary monotonically, so coverage changes at most once. To the right, use the last columns instead. Each of the at most $4k$ marks thus distinguishes the two ends of at most one remaining step or part. In total at most $8k+2<\rho$ are unreliable.

For a reliable $[i,j]$, a vertex of $Z_i\Del Z_j$ meets just one of the two overlapping blocks in $H$. Its interval has an endpoint in $\mathcal H_i\Del\mathcal H_j$. No column there is marked.
\end{proof}

\proofstep{Room at both ends.}
Suppose we have reliable steps or parts $[i,u]$ and $[t,j]$ with $i<u<v<t<j$. Compare the union and intersection of $\mathcal H_u,\mathcal H_t$ with those of $\mathcal H_i,\mathcal H_j$. Every vertex gained or lost belongs to
\[
    (Z_i\Del Z_u)\cup(Z_t\Del Z_j)\subseteq U_{ab}\setminus C_{ab},
\]
since every candidate sees $C_{ab}$ and has no neighbor outside $U_{ab}$. All these vertices are intact by \lem{cl:reliable}. The intersection stays nonempty. To apply \prp{cl:four}, it therefore suffices that the union grows and the intersection shrinks strictly at both ends.

For an increasing sequence, take a reliable step among the first $\rho$ steps and another among the last $\rho$. They lie on opposite sides of $v$ since $g=4\rho$. Moving from $u$ to $i$ moves the left end of the union and the right end of the intersection to the left. Moving from $t$ to $j$ moves the other two ends to the right (\fig{fig:increase}).

\begin{figure}[!htb]
\hypertarget{view-fig:increase}{}
\centering
\begin{tikzpicture}[x=1.04cm,y=.68cm,every node/.style={inner sep=1pt}]
\foreach \l/\r/\col in {.9/2.1/ink,12/13.2/ink,4.9/6.1/sea,8/9.2/sea}{
  \fill[\col!11] (\l,.31) rectangle (\r,4.82);}
\foreach \x in {2.1,4.9,9.2,12}{\draw[cut] (\x,.23)--(\x,4.91);}
\draw[ink,thick] (2.1,4.95)--(2.1,5.22)--(12,5.22)--(12,4.95);
\node[text=ink,fill=white] at (7.05,5.22) {outer block};
\draw[sea,thick] (4.9,.20)--(4.9,-.07)--(9.2,-.07)--(9.2,.20);
\node[text=sea,fill=white] at (7.05,-.07) {inner block};
\foreach \l/\r/\y/\n/\c in {.9/8/4.4/i/rulegray,2.1/9.2/3.54/u/ink,4.9/12/1.66/t/ink,6.1/13.2/.8/j/rulegray}{
 \draw[iv,\c] (\l,\y)--(\r,\y);
 \node[anchor=east] at (.65,\y) {$\n$};
 \fill[\c] (\l,\y) circle (1.4pt) (\r,\y) circle (1.4pt);}
\draw[rulegray!45,densely dotted] (.94,2.6)--(13.2,2.6);
\node[anchor=east,text=rulegray] at (.65,2.6) {$v$};
\foreach \l/\r/\y/\col in {2.1/.9/3.91/ink,12/13.2/1.23/ink,4.9/6.1/1.23/sea,9.2/8/3.91/sea}{
 \draw[-{Stealth[length=1.6mm]},\col,thick] (\l,\y)--(\r,\y);}
\end{tikzpicture}
\figcap{An increasing sequence in $H$, with the position of the removed vertex $v$ indicated. The cuts use $u,t$. Comparing them with $i,j$ adds the blue strips to the union and removes the green strips from the intersection.}
\label{fig:increase}
\end{figure}

For a nested sequence the two ends need not both move. This is where the endpoint test matters. If the first and last blocks of a reliable part share an end in $H$, we can use that end to construct a local model passing the test. Consequently, a failed test guarantees room on both sides (\fig{fig:nesting}).

\begin{figure}[!htb]
\hypertarget{view-fig:nesting}{}
\centering
\begin{tikzpicture}[x=.78cm,y=.67cm]
\foreach \d/\txt in {0/{(a) A passing part $[a,b]$},10.5/{(b) A reliable part $[i,j]$ that fails}}{
 \begin{scope}[shift={(\d,0)}]
  \node[panel] at (-.24,4.86) {\txt};
  \foreach \x in {1,...,8}{
   \draw[black!29,thin] (\x,3.85) rectangle ++(1,.48);}
 \end{scope}}
\fill[ink!12] (8,3.85) rectangle (9,4.33);
\draw[ink] (8,3.85) rectangle (9,4.33);
\node at (8.50,4.095) {$Z_b$};
\draw[cut] (8,3.80)--(8,-.12);
\foreach \l/\y/\name in {1/3.39/\mathcal{T}_a,3/2.77/\mathcal{T}_u,5/2.15/\mathcal{T}_t,8/1.53/\mathcal{T}_b}{
 \node[anchor=east] at (.95,\y) {$\name$};
 \draw[iv,ink] (\l+.14,\y)--(8.86,\y);}
\draw[iv,rust] (1.14,.91)--(4.55,.91);
\node[anchor=west,text=rust] at (4.62,.91) {$z\in L_{ab}$};
\draw[iv,sea] (4.14,.29)--(8.86,.29);
\node[anchor=east,text=sea] at (4.05,.29) {$w$};
\draw[thin,black!35] (9.80,-.08)--(9.80,5.07);
\begin{scope}[shift={(10.5,0)}]
\foreach \x in {1,2,7,8}{
 \draw[draw=sea!65,fill=sea!12] (\x,3.85) rectangle ++(1,.48);}
\foreach \x in {3,7}\draw[cut] (\x,3.8)--(\x,-.12);
\foreach \l/\r/\y/\name in {1/9/3.36/\mathcal{H}_i,3/7/2.65/\mathcal{H}_j}{
 \node[anchor=east] at (.95,\y) {$\name$};
 \draw[iv,ink] (\l+.14,\y)--(\r-.14,\y);}
\foreach \l/\r/\dotx/\y/\name in {1.15/2.78/2.78/1.72/d_L,7.22/8.85/7.22/1.72/d_R,1.14/1.83/1.83/.61/e_L,8.17/8.86/8.17/.61/e_R}{
 \draw[iv,rust] (\l,\y)--(\r,\y);
 \fill[rust] (\dotx,\y) circle (2pt);
 \node[below=1pt,text=rust] at ({(\l+\r)/2},\y) {$\name$};}
\end{scope}
\end{tikzpicture}
\figcap{In (a) the local blocks end at $Z_b$. Unlike $z\in L_{ab}$, the vertex $w$ enters $\mathcal T_t$ from the left but misses the first column of the path. In (b) the shaded columns in $H$ supply witnesses at both ends. We use one such part for each splice.}
\label{fig:nesting}
\end{figure}

\begin{proposition}\label{pr:failed}
Suppose no part of the nested sequence passes and $v$ is its middle vertex. For every reliable part $[i,j]$, the block $\mathcal H_i$ extends strictly beyond $\mathcal H_j$ at both ends.
\end{proposition}
\begin{proof}
If the blocks share an end, orient $H$ so that $\mathcal H_i$ consists of a nonempty prefix followed by $\mathcal H_j$. We construct a clique path passing the test.

Restrict the path to $\mathcal H_i$ and contract $\mathcal H_j$ to one column. The vertices in $D(i,j)=Z_i\setminus Z_j$ are intact by \lem{cl:reliable}, so every old pair outside the completion of $Z_j$ has its input status. Since $v$ lies outside the part, either $v<i$ or $v>j$. In the first case $Z_i\subseteq Z_v$, so insert $v$ throughout. In the second case $Z_v\subseteq Z_j$, so insert $v$ only in the completed column. This gives a model of $F_{ij}$ with last column $Z_j$.

Each prefix column contains a vertex of $D(i,j)$, as otherwise the first column of $\mathcal H_j$ would contain it. Thus the prefix columns stay maximal. Only the last column contains $j$, so this is a clique path.

Consider $w\in L_{ij}$. It cannot be $v$, since $v$ either sees all of $Z_j$ or misses $D(i,j)$. All vertices of $D(i,j)$ are intact and occur only in the prefix within $\mathcal H_i$. Since $Z_w$ meets $D(i,j)$, \prp[(a)]{pr:blocks} puts $w$ in the prefix as well. If $w$ is touched, reliability excludes both endpoints from the prefix, so $w$ spans it.

If $w$ is intact, it still has a neighbor outside $Z_i$ and misses an old vertex of $Z_j$. Indeed, if it misses $v$, it also misses the last candidate $b$ of the full sequence, since $Z_b\subseteq Z_v$ and $b\in Z_j$. Reaching the exterior neighbor on the right would force $w$ to span $\mathcal H_j$. Hence $w$ reaches the exterior on the left and occurs in the first column. This proves that $[i,j]$ passes, a contradiction.
\end{proof}

When no part passes, there are $2\rho$ parts on each side of $v$. Choose a reliable $[i,u]$ before $v$ and a reliable $[t,j]$ after it. The outer block is $\mathcal H_u$ and the inner block is $\mathcal H_t$. By \prp{pr:failed}, enlarging the former to $\mathcal H_i$ and shrinking the latter to $\mathcal H_j$ gives the strict changes needed for \prp{cl:four}.

\proofstep{A common right endpoint.}
Let $[a,b]$ be the first passing part and use its witnessing local model. All candidate blocks are suffixes ending at $Z_b$ (\fig[(a)]{fig:nesting}). There is no right entry into the local inner block. We must still match right entries into the outer block of $H$ after the inner splice.

\begin{proposition}\label{pr:passed}
Let $[a,b]$ be a passing part with middle vertex $v$. Use a local model with $L_{ab}$ in the first column and $Z_b$ last. If $[u-1,u]$ and $[t-1,t]$ are reliable steps with $a<u<v<t\le b$, the blocks of $u,t$ satisfy the end conditions of \prp{cl:substitute} for both splices after orienting the path of $H$ and its inner copy independently.
\end{proposition}
\begin{proof}
In the local model the outer and inner blocks have vertex sets $R=Z_u$ and $S=Z_t$.

\proofstep{Left entries.}
For $q\in\{u,t\}$ the column immediately preceding $\mathcal T_q$ lies in $\mathcal T_{q-1}$. It contains a vertex $d$ of $D(q-1,q)$, by maximality. All vertices of this difference are intact and lie outside $Z_b$, so their adjacencies to old vertices of $Z_q$ agree in both models. Orient the path of $H$ for $q=u$, and the inner copy for $q=t$, with $d$ to the left of $\mathcal H_q$.

An old vertex entering $\mathcal T_q$ from the left meets $d$, so it enters $\mathcal H_q$ from the left as well. Conversely, $\mathcal H_{q-1}$ extends to the left of $\mathcal H_q$ to meet $d$. The column just before $\mathcal H_q$ therefore contains a member of $D(q-1,q)$. In the local model every such member lies to the left of $\mathcal T_q$. Hence a left entry into $\mathcal H_q$ also forces a left entry into $\mathcal T_q$.

This settles the inner splice. For the outer splice, a vertex needing a match for $R$ has a required neighbor outside $R$ and hence outside $S$. It is never trimmed in the inner splice, so its left entry is preserved.

\proofstep{Right entries.}
Let $w$ need a match for $R$ and enter $\mathcal H_u$ from the right. By \sect{sec:copy} it cannot also enter from the left. Thus it does not enter $\mathcal T_u$ from the left. Since $\mathcal T_u$ is a proper suffix, $w$ misses the first column and has no neighbor in $Z_a\setminus Z_u$. Its required neighbor outside $R$ must lie outside $Z_a$.

The first column contains $L_{ab}$ by the endpoint test, so $w\notin L_{ab}$. As $w$ has a neighbor outside $Z_a$, the definition of $L_{ab}$ gives
\[
  Z_w\cap D(a,b)=\varnothing \qquad\text{or}\qquad Z_b\subseteq Z_w.
\]
In the first case $w$ itself cannot belong to $D(a,b)$. In the second $b\in Z_w$. Thus $w\in Z_b$ in either case, so it occurs in the last local column. We show that it still occurs there after the inner splice.

If $w$ does not enter $\mathcal T_t$ from the left, neither does it enter $\mathcal H_t$ from the left in the orientation of the inner copy. Its required neighbor outside $S$ forces it to enter from the right. Hence it occurs in the last copied column.

Otherwise $w$ enters $\mathcal T_t$ from the left, as in \fig[(a)]{fig:nesting}. The preceding column contains a vertex of $D(a,b)$ adjacent to $w$ in $G$, so the second alternative holds. Moreover, $w$ spans $\mathcal T_t$ and meets every vertex of $Z_t\setminus Z_b$ there. These adjacencies belong to $G$, since temporary edges lie within $Z_b$. Thus $Z_t\subseteq Z_w$. No pair inside $S$ forbids extending $w$ throughout the copy. In both cases $w$ reaches the last column of the modified outer block.
\end{proof}

\begin{proof}[Proof of \lem{le:erase}]
For a passing part, \lem{cl:reliable} supplies a reliable step among its first $\rho$ steps and another among its last $\rho$, as required by \prp{pr:passed}. In the other cases \prp{cl:four} applies. The two splices restore $v$ in polynomial time and preserve every unedited pair. We use only a subset of the given edits, so \RR{2} is safe for all $x,y$.
\end{proof}

\section{Reducing Clique Paths}\label{sec:path}

We prove \lem{le:path} and the safety of \RR{3}. First we rearrange the clique path of $G-X$ into a small number of pieces (\sect{sec:partition}). Within each uniform run we identify the vertices to keep and give the replacement rule (\sectpair{sec:anchors}{sec:build}). Counting the vertices left when the rule stops proves \lem{le:path} in \sect{sec:finishlong}.

For the first two reduction rules, we can restore a removed vertex using a subset of the given edits. For \RR{3}, deleting one edge may save several additions. We use minimum cuts to preserve this trade-off for all choices of costs. In \sect{sec:transfer}, we realize a cut while temporarily allowing extra intersections. In \sectrange{sec:restore}{sec:separate}, we remove these extra intersections without increasing the editing cost.

\subsection{Partitioning the Clique Path}\label{sec:partition}

Fix $X$ such that $I=G-X$ is an interval graph. Write $S(v)=N_G(v)\cap X$ for $v\in V(I)$. A clique path of $I$ determines all adjacencies within $I$ but gives no information about $S(v)$. As in the example of the two stars in \sect{sec:kernel}, we would like to bring together vertices that agree on $X$. In doing so we must keep the columns of each vertex consecutive.

Each column has a vertex starting there and a vertex ending there, possibly the same vertex. Otherwise the column would be contained in the preceding or the following column. We call these vertices its \emph{witnesses}.

\begin{localdef}
A block of columns is a \emph{uniform run} if there are a set $Z_0$ of vertices spanning the block and a set $S\subseteq X$ such that
\begin{enumerate}
\item every vertex $v$ occurring in the block outside $Z_0$ satisfies $S(v)=S$, and
\item every column in the block has both a starting and an ending witness outside $Z_0$.
\end{enumerate}
\end{localdef}

We partition the path into \emph{pieces}, each a uniform run or a single column. Vertices whose blocks lie strictly between two columns of a run have the same neighbors in $X$. Any neighbor in $I$ whose block extends beyond this region must reach one of the two columns. The witnesses will let us locate these columns in a solution.

To count the pieces, we group runs by their neighbors in a fixed set $B$. The next lemma bounds the number of groups in terms of $\nu(B)$, the number of distinct closed neighborhoods in $B$. We will use it again to count the groups of components left by \RR{3}.

\begin{figure}[!htb]
\hypertarget{view-fig:counting}{}
\centering
\begin{tikzpicture}[x=1cm,y=1cm, every node/.style={inner sep=1pt}]
\foreach \i in {1,...,6}{
  \pgfmathsetmacro{\xx}{2.32*(\i-1)}
  \fill[black!3,rounded corners=2pt] (\xx-.86,.23) rectangle (\xx+.86,2.68);
  \draw[iv,black!70,line width=2.4pt] (\xx-.70,.43)--(\xx+.70,.43);
  \node[below] at (\xx,.22) {$C_{\i}$};
}
\foreach \name/\l/\r/\y/\col in {a/1.83/7.33/2.40/ink,{a'}/2.35/7.53/1.84/ink,b/4.23/9.81/1.28/sea}{
 \draw[iv,\col,line width=1.4pt] (\l,\y)--(\r,\y);
 \fill[\col] (\l,\y) circle (1.35pt) (\r,\y) circle (1.35pt);
 \node[anchor=east,text=\col] at (\l-.12,\y) {$\name$};
}
\node[anchor=east] at (-.95,-.74) {$N_G(C_i)\cap B$};
\foreach \i/\nb in {1/{\varnothing},2/{\{a,a'\}},3/{\{a,a',b\}},4/{\{a,a',b\}},5/{\{b\}},6/{\varnothing}}{
  \node at ({2.32*(\i-1)},-.74) {$\nb$};}
\end{tikzpicture}
\figcap{Each $C_i$ occupies the dark interval below it. The vertices $a,a'$ have the same closed neighborhood. They enter $N_G(C_i)\cap B$ together at $C_2$ and leave together at $C_5$.}
\label{fig:counting}
\end{figure}

\begin{lemma}\label{le:groups}
Let $(G,k,x,y)$ be a yes-instance, $B\subseteq V(G)$, and $C_1,\ldots,C_t$ disjoint nonempty connected sets in $G-B$ with no edges between distinct sets. The sets $N_G(C_i)\cap B$ take at most $2\nu(B)+2k+1$ distinct values.
\end{lemma}
\begin{proof}
Take one representative of each distinct closed neighborhood in $B$. Vertices with the same closed neighborhood agree on all vertices outside $B$, so the representatives suffice to distinguish the sets.

Fix a solution and set aside the at most $2k$ sets $C_i$ containing a touched vertex. The remaining sets are still connected and pairwise nonadjacent. Order them by the disjoint intervals they occupy in the solution (\fig{fig:counting}). Each representative meets a consecutive subsequence. These contacts agree with $G$ even if the representative was touched, since the remaining sets consist of untouched vertices.

Thus each representative accounts for at most two changes. This gives at most $2\nu(B)+1$ neighborhoods, plus at most $2k$ from the sets put aside.
\end{proof}

We use \lem{le:groups} to bound the number of pieces after regrouping the runs. Recall that $g=4\rho=40(k+1)$ and $h=g^5$. Write $g_X=\max\{g,2k+2|X|\}$. In the algorithm of \thm{th:main}, $|X|\le 8k$ and hence $g_X=g$.

\begin{lemma}\label{le:uniform}
Given $G,k,X$ with $I=G-X$ an interval graph, we can construct in deterministic polynomial time a clique path of $I$ partitioned into uniform runs and single columns. If $(G,k,x,y)$ is a yes-instance to which neither \RR{1} nor \RR{2} applies, the partition has at most $10g_Xh$ pieces.
\end{lemma}
\begin{proof}
Start with any clique path of $I$. We first set aside vertices to make adjacent vertices agree on $X$. We then group the runs that can be moved without splitting any vertex's block.

\proofstep{Selecting columns.}
For each edge $uv$ of $I$ with $S(u)\ne S(v)$, consider the block $P_u\cup P_v$. Scan these blocks in order of increasing right endpoint. If the current block contains no selected column, select its last column and record the pair $u,v$. The blocks causing selections are disjoint, since each new one starts after the last selected column.

On a yes-instance there are at most $g_X$ selections. Indeed, in a solution at most $2k$ recorded pairs have a touched vertex. For every other pair the two intervals still intersect, and distinct such pairs still occupy disjoint regions, possibly in a different order. For $w\in S(u)\Del S(v)$, the interval of $w$ meets exactly one of the two intervals. It must have an endpoint in their union. Disjoint regions require distinct endpoints, of which there are at most $2|X|$.

\proofstep{Finding runs that can move.}
Let $Z$ be the union of the selected columns. Each edge witnessing disagreement on $X$ has an endpoint in $Z$. Mark the first and last columns of every vertex of $Z$ and make each marked column a single piece. In a gap of unmarked columns, the set $Z_0$ of vertices of $Z$ present is constant. Every column has both witnesses outside $Z$, and all its vertices outside $Z$ agree on $X$ since they form a clique in $I-Z$. Split the gap into maximal runs with the same $S$.

Keep a run in place if a vertex outside $Z$ continues past either end of the run. This can happen only at an end of the gap, since consecutive columns sharing such a vertex agree on $S$. For every other run, all its vertices outside $Z$ occur only in that run and have exactly the neighbors $S\cup Z_0$ in $X\cup Z$.

\begin{figure}[!htb]
\hypertarget{view-fig:runs}{}
\centering
\begin{tikzpicture}[x=.98cm,y=.71cm,every node/.style={inner sep=1pt}]
\foreach \y/\ttl in {3.25/{Before},.62/{After}}{
 \node[anchor=east] at (1.20,\y) {\ttl};
 \fill[rulegray!12] (11.80,\y-.43) rectangle (12.73,\y+1.04);
 \draw[iv,rulegray] (1.50,\y+.80)--(12.265,\y+.80);
 \fill[rulegray] (12.265,\y+.80) circle (1.6pt);
 \node[anchor=east,text=rulegray] at (1.32,\y+.80) {$z$};
 \node at (12.265,\y) {$M_j$};
 \draw[rounded corners=1.5pt,draw=ink!55,fill=ink!7] (13.1,\y-.4) rectangle ++(1.68,.80);
 \node[text=ink] at (13.94,\y) {$A_4$};}
\foreach \idx/\name/\col in {0/{A_1}/ink,1/{B_1}/sea,2/{A_2}/ink,3/{B_2}/sea,4/{A_3}/ink}{
 \pgfmathsetmacro{\leftx}{1.66+2.02*\idx}
 \draw[fill=\col!7,draw=\col!55,rounded corners=1.5pt] (\leftx,2.85) rectangle ++(1.68,.80);
 \node[text=\col] at (\leftx+.84,3.25) {$\name$};}
\foreach \idx/\name/\col in {0/{A_1}/ink,1/{A_2}/ink,2/{A_3}/ink,3/{B_1}/sea,4/{B_2}/sea}{
 \pgfmathsetmacro{\leftx}{1.66+2.02*\idx}
 \draw[fill=\col!7,draw=\col!55,rounded corners=1.5pt] (\leftx,.22) rectangle ++(1.68,.8);
 \node[text=\col] at (\leftx+.84,.62) {$\name$};}
\draw[->,ink,thick] (6.54,2.76) to[out=-102,in=77] (4.52,1.55);
\draw[->,ink,thick] (10.58,2.76) to[out=-98,in=60] (6.54,1.55);
\foreach \l/\r/\c/\txt in {1.66/7.38/ink/{S_A\cup\{z\}},7.72/11.42/sea/{S_B\cup\{z\}},13.1/14.78/ink/{S_A}}{
  \draw[\c] (\l,.06)--(\l,-.10)--(\r,-.10)--(\r,.06);
  \node[below,text=\c] at ({(\l+\r)/2},-.14) {$\txt$};}
\end{tikzpicture}
\figcap{The $A$-runs and $B$-runs have neighborhoods $S_A$ and $S_B$ in $X$, respectively. Since $z$ ends at $M_j$, inserting $A_4$ among $A_1,A_2,A_3$ would split its block.}
\label{fig:runs}
\end{figure}

\proofstep{Grouping and counting.}
Group the movable runs by $S\cup Z_0$ (\fig{fig:runs}). Within each group, move the other runs immediately after the first, keeping their relative order. No vertex outside $Z$ crosses a cut where a run is removed or inserted. The same set $Z_0$ occurs throughout the first run and all inserted runs. Every vertex of $Z$ crossing the insertion point therefore spans all inserted columns, and no vertex of $Z$ gains a separate block. The columns still form a clique path, with one uniform run per group. All steps use only the input path and neighborhoods in $G$ and take polynomial time.

For the count, suppose the yes-instance is reduced under \RR{1} and \RR{2}. The proof of \lem{le:width} gives $\nu(Z)\le g_Xh$, since each selected column contributes at most $h$ distinct closed neighborhoods. Equal closed neighborhoods in $G$ give identical blocks in $I$. Hence there are at most $2g_Xh$ marked columns and at most $2g_Xh+1$ gaps, each with at most two runs kept at its ends.

Take one vertex outside $Z$ per movable run before grouping. These vertices are independent, and their neighborhoods in $X\cup Z$ distinguish the groups. Applying \lem{le:groups} to these singleton sets gives at most $2(g_Xh+|X|)+2k+1$ groups. The total number of pieces is at most
\[
  2g_Xh+2(2g_Xh+1)+2(g_Xh+|X|)+2k+1\le 10g_Xh .\qedhere
\]
\end{proof}

\subsection{Choosing Columns for a Replacement}\label{sec:anchors}

Fix a uniform run with sets $S,Z_0$. We will use two pairs of columns. The \emph{inner pair} delimits the region in which we compute a cut. To realize the cut we may need to move intervals past one or both inner columns. We therefore choose an \emph{outer pair} farther apart and preserve the two outer covering sets throughout the transfer.

A solution may change the order of intervals. To locate a column $M_j$ in the solution, choose an ending witness $p_j$ and a starting witness $q_j$ outside $Z_0$. In the input their blocks intersect only at $j$. Since both have neighborhood $S$ in $X$, \prp[(b)]{pr:blocks} gives
\begin{equation}\label{eq:extension}
              N_G[p_j]\cap N_G[q_j]=M_j\cup S .
\end{equation}
We call a point in the solution covered by exactly $M_j\cup S$ an \emph{anchor} for $M_j$. This set need not be a clique in $G$. The following lemma only requires the two witnesses at each chosen column, so it also applies to the input model after a replacement.

\begin{lemma}\label{le:comparison}
In an interval model of $G-X$, reserve columns with a starting and an ending witness each, all chosen witnesses having the same neighborhood $S$ in $X$. In any interval representation of a solution we can discard fewer than $\rho$ reserved columns and assign distinct anchors to the rest.
\end{lemma}
\begin{proof}
Discard columns with a touched witness. This loses at most $4k$ columns, since each vertex starts once and ends once. For each remaining column $M_j$ let $J_j$ be the intersection of the two witness intervals in the solution. By~\eqnref{eq:extension} and the common point property, the intervals meeting $J_j$ are precisely those of $M_j\cup S$. They may meet $J_j$ at different points.

The $J_j$ are pairwise disjoint. Otherwise the witnesses of two columns would form a clique in the solution and hence in $G-X$, since they are untouched. Their common input column would have to equal both columns.

Discard the leftmost and rightmost $J_j$, if present. Every interval of $S$ meets both extremes and hence spans all remaining $J_j$. Finally discard $M_j$ if an edge within it was deleted. The two now disjoint intervals must both meet $J_j$, so $J_j$ spans the gap between them. As the $J_j$ are disjoint, each deletion costs at most one column.

For a surviving $M_j$, its intervals and $J_j$ pairwise intersect. Their common point is an anchor. We discarded at most $5k+2<\rho$ columns.
\end{proof}

For each region where we may replace vertices, we reserve $\rho$ disjoint quadruples of columns. By \lem{le:comparison}, some quadruple has all four anchors in the solution. We must be able to use whichever quadruple survives.

\proofstep{Outer pairs and stretches.}
If the run has fewer than $2\rho$ columns, stop on this run. Otherwise pair its first column with its last and continue inwards until we have $\rho$ outer pairs. Let $F$ be the union of the two columns of the innermost outer pair.

An interval meeting the interior of this pair and reaching any outer column must belong to $F$. We choose each inner pair so that every such interval meets both inner columns or neither. Split the columns strictly inside the innermost outer pair into maximal blocks $J$ on which $M_j\cap F$ is constant. Call each such block a \emph{stretch}. Every member of $F$ spans a given stretch or misses it.

\proofstep{Inner pairs.}
Consider each stretch $J$ with at least $2\rho$ columns. Pair its first column with its last and work inwards for $\rho$ pairs. Match the $r$th inner pair with the $r$th outer pair, for $1\le r\le\rho$. This gives $\rho$ disjoint quadruples
\[
             a<b_1<b_2<c
\]
for this stretch, with $a,c$ the outer columns and $b_1,b_2$ the inner columns. We will replace only vertices lying strictly between the columns of every inner pair of $J$.

\begin{figure}[!htb]
\hypertarget{view-fig:levels}{}
\centering
\begin{tikzpicture}[x=.91cm,y=.61cm]
\fill[ink!5] (4.10,.17) rectangle (12.18,6.48);
\fill[sea!9] (6,.17) rectangle (10.1,6.48);
\draw[thin] (.25,0)--(15.4,0);
\foreach \x in {.64,1.2,1.76,13.88,14.44,15.0}{
 \fill[ink!14] (\x-.10,-.15) rectangle (\x+.10,6.56);}
\foreach \x/\txt in {1.20/a,14.44/c}{
 \draw[ink,thick] (\x,-.15)--(\x,6.56);
 \node[below,text=ink] at (\x,-.13) {$\txt$};}
\foreach \x/\txt in {6/{b_1},10.1/{b_2}}{
 \draw[cut] (\x,-.15)--(\x,6.58);\node[below] at (\x,-.13) {$\txt$};}
\draw[iv,ink] (.12,6.17)--(14.73,6.17) (.55,5.56)--(3.77,5.56) (12.54,5.56)--(15.42,5.56);
\node at (8.04,5.56) {members of $F$};
\draw[iv,rust] (1.76,4.91)--(12.87,4.91);
\fill[rust] (1.76,4.91) circle (1.85pt);
\fill[rust] (12.87,4.91) circle (1.85pt);
\node[anchor=west,text=rust] at (12.97,4.91) {$v$};
\draw[iv,sea] (4.78,4.23)--(8.04,4.23) (5.57,3.7)--(6.92,3.7);
\node[anchor=east] at (4.64,3.98) {$U\setminus V$};
\draw[iv,sea] (8.23,3.04)--(10.73,3.04) (7.56,2.51)--(12.5,2.51);
\node[anchor=west] at (12.61,2.82) {$V\setminus U$};
\draw[iv,ink] (3.99,1.79)--(10.27,1.79);
\node[anchor=west] at (10.38,1.79) {$U\cap V$};
\draw[iv,sea] (6.41,1.09)--(7.71,1.09) (7.24,.56)--(9.30,.56);
\node[anchor=west] at (9.38,.77) {$T$};
\draw[<->,ink] (4.10,6.85)--node[above] {stretch $J$} (12.18,6.85);
\end{tikzpicture}
\figcap{The columns $a,c$ form an outer pair and $b_1,b_2$ an inner pair. The vertex $v$ belongs to $F$ because it covers the leftmost column defining $F$. It spans $J$ but misses $a,c$. The intervals below $v$ meet just $b_1$, just $b_2$, both inner columns, or neither.}
\label{fig:levels}
\end{figure}

\begin{localdef}
Fix one quadruple. Its \emph{terminal sets} are $U=M_{b_1}\setminus F$ and $V=M_{b_2}\setminus F$. A vertex in $U\cap V$ is a terminal on both sides. Let $T$ consist of the vertices strictly between the inner columns, and let $P$ be the set on which we compute the cut. Thus
\[
  T=\{v\in V(I): b_1<\ell(v)\le r(v)<b_2\},\qquad P=U\cup T\cup V.
\]
\end{localdef}

The set $P$ consists exactly of the vertices of $I-F$ meeting $[b_1,b_2]$ (\fig{fig:levels}). All of them lie strictly inside every outer pair. The covering sets at the two inner anchors are $\Din\cup U$ and $\Din\cup V$, where
\[
    \Din=(M_{b_1}\cap F)\cup S=(M_{b_2}\cap F)\cup S .
\]
Every vertex of $T$ has precisely the neighbors $\Din$ outside $P$. Indeed, any neighbor in $I$ meets $[b_1,b_2]$, and the only members of $F$ it can meet are those spanning $J$. Its neighbors in $X$ are exactly $S$ by uniformity.

\subsection{One Replacement for All Costs}\label{sec:build}

Consider a point between the two inner anchors in a solution. It divides the intervals of $P$ into those on its left, those covering it, and those on its right. Any input edge from left to right has been deleted. We will let the intervals covering the point span the segment between the anchors. As in \fig{fig:trade}, each such \emph{bridge} may have to meet several outside intervals. We denote the cost of a bridge by $d$. Even for fixed $y$, this cost depends on the solution.

\begin{localdef}
For an inner pair with terminals $U,V$, a \emph{cut} is a partition $(L,Q,R)$ of $P$ with $U\subseteq L\cup Q$ and $V\subseteq R\cup Q$. The vertices of $Q$ are bridges. In particular, $U\cap V\subseteq Q$. Write $E_G(L,R)$ for the edges between $L$ and $R$. For integers $x\ge 1$ and $d\ge 0$, the cut costs
\begin{equation}\label{eq:cost}
                       x|E_G(L,R)|+d|Q|.
\end{equation}
Write $\lambda_P(x,d)$ for the minimum cut cost capped at $k+1$.
\end{localdef}

For the path in \fig{fig:trade}, take $U=\{a,u\}$, $V=\{v,b\}$ and $P=U\cup V$. Without a bridge we pay $x$ for $uv$. With $u$ as the only bridge we pay $d=3y$ and no edge crosses. The minimum before capping is $\min\{x,3y\}$.

\proofstep{Computing a cut.}
We minimize~\eqnref{eq:cost} by one directed minimum cut~\cite{FF56}. Split each vertex into an input and an output, with a capacity-$d$ arc from input to output and an infinite reverse arc. Each edge gives two capacity-$x$ arcs, from each output to the other input. Use infinite capacity from the source to all inputs of $U$ and from all outputs of $V$ to the sink. Any capacity above the sum of the finite capacities suffices for infinity.

A finite cut puts both copies on the source side for $L$, both on the sink side for $R$, and only the input on the source side for $Q$. Conversely, every allowed partition gives such a cut. Each bridge pays for its split arc, and an edge contributes exactly one arc if it joins $L$ to $R$ and none otherwise.

\proofstep{Marking for all costs.}
The replacement must be chosen without knowing which quadruple will be used in a solution or what the corresponding bridge cost will be. We therefore need to preserve minimum cut values up to $k$ for all reserved inner pairs and all relevant costs. For a particular cut of cost at most $k$ with $d>0$, we mark its bridges and both endpoints of its crossing edges. This marks at most $2k$ vertices. Preserving just one cut can change the answer for other costs, even on a path.

Take $k=1$ and a path $u_0,u,a,b,c,v,v_0$ with terminals $U=\{u_0,u\}$, $V=\{v,v_0\}$. For $(x,d)=(1,1)$ a minimum cut uses $u$ as its only bridge and puts $a,b,c$ on the right. Only $u$ is marked. Replacing $a,b,c$ by two adjacent vertices, both adjacent to $u$ and $v$, preserves this cut. Now raise $d$ to $2$. Cutting $ab$ still costs $1$ in the original path. After the replacement, a cut without bridges must cut two edge-disjoint paths from $u$ to $v$, while a bridge alone costs $2$.

For each of the $\rho$ inner pairs in $J$ and each $x,d\in\{1,\ldots,k+1\}$, compute one minimum cut. If its cost is at most $k$, mark its bridges and the endpoints of its crossing edges. Take the union of all marks. Larger costs are equivalent to $k+1$ for the capped minimum. For $d=0$ the cut $Q=P$ costs zero, so no marks are needed.

\begin{localdef}
Let $B_J$ consist of all vertices in the first or last $\rho$ columns of $J$, together with all vertices marked for $J$. For $|J|<2\rho$ take $B_J=\adj{J}$.
\end{localdef}

Every vertex in $\adj{J}\setminus B_J$ lies strictly between the columns of every inner pair of $J$. For any component $C$ of $G[\adj{J}\setminus B_J]$, all its neighbors in $I$ outside $C$ belong to $B_J$, and its neighbors in $X$ form the set $S$. Thus
\[
              N_G(C)=S\cup\bigl(N_G(C)\cap B_J\bigr).
\]
We group components by this external neighborhood. A vertex need only meet one member of a component to be its neighbor (\fig{fig:contract}).

\begin{figure}[!htb]
\hypertarget{view-fig:contract}{}
\centering
\begin{tikzpicture}[x=.80cm,y=.71cm]
\foreach \x/\labeltext in {0/{(a) Two components},10.6/{(b) After replacement}}{
  \begin{scope}[shift={(\x,0)}]
  \node[panel] at (0,4.18) {\labeltext};
  \draw[iv,ink] (.8,3.44)--(8.2,3.44) (2.72,2.92)--(7.11,2.92);
  \node[left] at (.8,3.44) {$p$};
  \node[left] at (2.72,2.92) {$q$};
  \draw[iv,ink] (7.59,2.4)--(8.74,2.4);
  \node[left] at (7.59,2.4) {$z$};
  \end{scope}}
\fill[sea!8] (1.25,.07) rectangle (3.82,2.17);
\fill[rust!7] (4.75,.07) rectangle (6.78,2.17);
\draw[cut] (2.72,2.84)--(2.72,1.45);
\draw[iv,sea] (1.25,1.87)--(2.15,1.87) (1.82,1.39)--(3.29,1.39) (3.14,.91)--(3.82,.91);
\draw[iv,rust] (4.75,1.87)--(5.52,1.87) (5.41,1.39)--(6.23,1.39) (6.14,.91)--(6.78,.91);
\node at (2.54,.38) {$C_1$};
\node at (5.77,.38) {$C_2$};
\draw[cut] (9.98,0)--(9.98,4.5);
\draw[cut] (11.85,.59)--(11.85,2.23) (14.42,.59)--(14.42,2.23);
\foreach \y in {1.87,1.39,.91}\draw[iv,sea] (11.85,\y)--(14.42,\y);
\node[anchor=west,align=left,font=\normalsize] at (14.73,1.39) {$k+1$ copies of the\\union of $C_1$};
\end{tikzpicture}
\figcap{Both components have external neighborhood $\{p,q\}$, although the top interval of $C_1$ misses $q$. For $k=2$ the six vertices are replaced by three copies of the interval spanned by $C_1$.}
\label{fig:contract}
\end{figure}

\formalrule{3} In a stretch $J$, group the components of $G[\adj{J}\setminus B_J]$ by their external neighborhoods in $G$. If a group with common neighborhood $N$ contains more than $k+1$ vertices in total, replace the entire group by a clique of $k+1$ vertices. Make each new vertex adjacent to exactly the vertices of $N$ outside the clique. Leave all other pairs unchanged.

Examine the runs and their stretches in path order and apply the rule to the first eligible group. Break ties by input order, using a fixed deterministic minimum-cut algorithm for marking. After a replacement the kernelization algorithm restarts with \RR{1}.

\RR{3} runs in deterministic polynomial time. Each column has a starting witness, so there are at most $|V(I)|$ columns. We compute $\rho(k+1)^2$ cuts per stretch only if it has at least $2\rho$ columns, in which case $k<|V(I)|$. Every replacement reduces the number of vertices.

To represent the new clique in $G-X$, give every new vertex the union of the intervals of any one component in the group. Connectivity makes this union an interval, and it meets exactly the old neighbors of the component in $I$. In particular, no reserved column or witness changes. For each inner pair of $J$, only the set $T$ changes in $P=U\cup T\cup V$. The marking ensures that this change preserves the capped cut values.

\begin{lemma}\label{le:preserve}
For every inner pair of the stretch in which \RR{3} is applied, let $P$ and $P'$ be the corresponding vertex sets before and after the replacement. Then
\[
      \lambda_P(x,d)=\lambda_{P'}(x,d)
       \qquad(1\le x\le k+1,\quad 0\le d\le k+1).
\]
\end{lemma}
\begin{proof}
Fix the pair and the costs. If $d=0$, both values vanish. Otherwise it suffices to transfer a minimum cut of cost at most $k$ in either direction without increasing its cost. Within the cut, each removed component and the new clique have the same external neighborhood $N_P=N\cap P=N\cap P'$.

\proofstep{From the original graph.}
Use the minimum cut chosen for marking. No removed vertex is a bridge or incident with a crossing edge. By connectivity, any one of the removed components lies on one side, with all of $N_P$ on that side or in $Q$. Put the new clique on that side at no extra cost.

\proofstep{From the smaller graph.}
If $N_P$ met both $L$ and $R$, each new vertex would pay for a bridge or a crossing edge to $N_P$. These charges are distinct and sum to at least $k+1$. Thus we can place all removed components on the side containing $N_P\setminus Q$, choosing either side if that set is empty. This adds no charge.
\end{proof}

\subsection{Counting the Remaining Vertices}\label{sec:finishlong}

The number $\nu(B_J)$ controls both $|B_J|$ by \RR{1} and the number of groups outside $B_J$ by \lem{le:groups}. We use these two bounds when \RR{3} stops.

\begin{lemma}\label{le:long}
Suppose $(G,k,x,y)$ is a yes-instance to which neither \RR{1} nor \RR{2} applies. Let $X$ be such that $G-X$ is an interval graph. If \RR{3} does not apply in a uniform run of a clique path of $G-X$, at most $10gh^2$ distinct vertices occur in the run.
\end{lemma}
\begin{proof}
Consider a block of at most $\rho$ consecutive columns of the run. Its two end columns contribute at most $2h$ distinct closed neighborhoods by the proof of \lem{le:width}. A vertex meeting the block but missing both ends lies strictly inside. Its two endpoints determine its neighbors in $I$, and its neighbors in $X$ are exactly $S$. There are at most $\rho^2\le h$ pairs of endpoints. Thus the entire block contributes at most $3h$ distinct closed neighborhoods.

\proofstep{One stretch.}
Apply the short-block bound to the first and last $\rho$ columns of $J$, or to all available columns at each end. Together these cover $J$ if $|J|<2\rho$. Otherwise each of the $\rho(k+1)^2$ cuts contributes at most $2k$ marks. In either case
\[
             \nu(B_J)\le 6h+2k\rho(k+1)^2\le 7h .
\]
Each closed neighborhood occurs at most $k+1$ times by \RR{1}. The remaining components all have the same neighbors $S$ in $X$. Hence \lem{le:groups} with $B=B_J$ bounds their number of groups by $2\nu(B_J)+2k+1$. Each group contains at most $k+1$ vertices since \RR{3} stopped. Adding the two contributions gives
\[
 |\adj{J}| \le (k+1)\nu(B_J)+(k+1)\bigl(2\nu(B_J)+2k+1\bigr) \le 22(k+1)h\le gh .
\]

\proofstep{One run.}
The first and last $\rho$ columns together contain at most $6(k+1)h$ vertices. They cover the run if it is too short to reserve outer pairs. Otherwise every member of $F$ covers at least one of the two columns defining $F$. It has at most one endpoint strictly between them. Since equal closed neighborhoods give identical blocks, $M_j\cap F$ changes at most $\nu(F)\le 2h$ times there. Thus there are at most $2h+1$ stretches. Counting a vertex in every stretch in which it occurs gives the upper bound
\[
                6(k+1)h+(2h+1)gh\le 10gh^2 .\qedhere
\]
\end{proof}

\begin{proof}[Proof of \lem{le:path}]
Use \lem{le:uniform} to partition the path. If no rule applies, there are at most $10g_Xh$ pieces. A single column contains at most $(k+1)h$ vertices by \lem{le:width}, and a uniform run contains at most $10gh^2$ vertices by \lem{le:long}. Since $|X|=O(k)$, we have $g_X=O(k)$ and $h=O(k^5)$. This gives $O(k^6)$ pieces with $O(k^{11})$ vertices in each.
\end{proof}

For a reduced yes-instance $(H,k,x,y)$ with $|X|\le 8k$, we have $g_X=g$. Counting $X$ separately and ordering $H-X$ by last column as in the proof of \thm{th:main} gives
\[
 |V(H)|\le 8k+100g^2h^3,\qquad
 |E(H)|\le \bigl((k+1)h+8k\bigr)|V(H)|.
\]

\subsection{Transferring a Solution}\label{sec:transfer}

To prove the safety of \RR{3}, let $G_1,G_2$ be the graphs before and after one replacement, in either order. Fix the costs $x,y$, capped at $k+1$. \par Given a solution of $G_1$, we can now select a quadruple with four anchors and determine the bridge cost. Using \lem{le:preserve}, we show that the edits in the given solution suffice to pay for a cut in $G_2$. Realizing this cut may, however, create additional intersections. For now, we allow some of these intersections at no cost.

\proofstep{The three vertex sets.}
Fix a reserved quadruple $a<b_1<b_2<c$ in the stretch where the replacement was made. The input models of $G_1-X$ and $G_2-X$ use the same coordinates. For $i\in\{1,2\}$ write $W_i=\{v\in V(G_i-X):a<\ell(v)\le r(v)<c\}$. The sets used in the transfer satisfy
\[
 \underbrace{T_i}_{\text{intervals to rebuild}}
 \ \subseteq\
 \underbrace{P_i=U\cup T_i\cup V}_{\text{vertices of the cut}}
 \ \subseteq\
 \underbrace{W_i}_{\text{between the outer columns}} .
\]
The first inclusion adds the terminals. The second holds because every vertex of $P_i$ lies strictly inside every outer pair. The inputs agree outside $T_i$, in particular on $U,V$ and $W_i\setminus T_i$. We rebuild the intervals of \emph{all} vertices in $T_i$, including those not removed by the rule.

Recall that each vertex of $T_i$ has exactly $\Din$ as its neighborhood outside $P_i$. For $W_i$ we have the weaker containment
\[
       N_{G_i}(W_i)\subseteq\Dout,\qquad \Dout=M_a\cup M_c\cup S .
\]
Indeed, an input neighbor outside $W_i$ must reach an outer column or belong to $S$. Also $\Din\subseteq W_i\cup\Dout$. The vertex $v$ in \fig{fig:levels}, for example, belongs to both $\Din$ and $W_i$.

\begin{localdef}
For the chosen outer columns $a,c$, an \emph{auxiliary model} of $G_i$ is an interval representation in which additions within $W_i$ are free. Every deletion costs $x$ and every other addition costs $y$.
\end{localdef}

\begin{lemma}\label{le:transfer}
Let $G_1,G_2$ be the graphs before and after an application of \RR{3}, in either order. Given a solution of $G_1$, we can select a quadruple reserved for the affected stretch and construct an auxiliary model of $G_2$ of no greater cost. This model has two distinct points covered by exactly $M_a\cup S$ and $M_c\cup S$, respectively.
\end{lemma}
\begin{proof}
Let $H$ be the given solution. All vertices removed or introduced lie strictly between every inner pair of the stretch. Thus the reserved columns and their chosen witnesses are unchanged in both input models. By \lem{le:comparison}, fewer than $\rho$ of these columns need be discarded in $H$. The $\rho$ quadruples are disjoint, so one has all four anchors.

Write $\alpha,s,t,\beta$ for the anchors of $a,b_1,b_2,c$. Orient the solution so that $s<t$. The covering sets at $s,t$ are $\Din\cup U$ and $\Din\cup V$. We make no assumption on the order of $\alpha,\beta$ relative to these points.

\proofstep{What the solution has paid.}
Choose a point $z\in(s,t)$ covered by as few intervals of $P_1$ as possible, say $\mu$. The intervals to its left, covering it, and to its right give a cut $(L_1,Q_1,R_1)$ with $|Q_1|=\mu$. Every input edge between $L_1$ and $R_1$ was deleted.

Let $Y$ consist of the vertices outside $W_1\cup\Dout$ whose intervals in $H$ meet $[s,t]$. Neither inner covering set contains such a vertex, so each of these intervals lies strictly in $(s,t)$. Each meets at least $\mu$ intervals of $P_1$, as we see by taking any point of the interval. Every such contact is an addition because $P_1\subseteq W_1$ and $N_{G_1}(W_1)\subseteq\Dout$.

\begin{figure}[!htb]
\hypertarget{view-fig:coverage}{}
\centering
\begin{tikzpicture}[x=.89cm,y=.73cm]
\foreach \off/\txt in {0/{(a) A given solution},9.15/{(b) Two bridges}}{
 \begin{scope}[shift={(\off,0)}]
 \node[panel] at (-.09,4.64) {\txt};
 \foreach \l/\r/\name in {2/2.56/{w_1},5.38/5.94/{w_2}}{
   \fill[rust!8] (\l,.47) rectangle (\r,4.08);
   \draw[iv,rust,line width=1.9pt] (\l,.68)--(\r,.68);
   \node[below=1pt,text=rust] at ({(\l+\r)/2},.68) {$\name$};}
 \foreach \xx/\name in {1/s,7/t}{
   \draw[cut] (\xx,.47)--(\xx,4.08);
   \node[below] at (\xx,.47) {$\name$};}
 \foreach \yy/\name in {3.74/p,2.74/q,1.74/r}{
   \node[anchor=east,inner sep=1pt] at (.67,\yy) {$\name$};}
 \draw[iv,ink] (.87,3.74)--(7.15,3.74);
 \end{scope}}
\draw[iv,ink] (.87,2.74)--(4.44,2.74) (3.62,1.74)--(7.70,1.74);
\draw[sea,dashed,thick] (3.09,.47)--(3.09,4.08);
\node[below,text=sea] at (3.09,.47) {$z$};
\draw[iv,ink] (10.02,2.74)--(16.15,2.74) (16.15,1.74)--(16.85,1.74);
\foreach \xx/\yy in {2.28/3.74,2.28/2.74,5.66/3.74,5.66/1.74,11.43/3.74,11.43/2.74,14.81/3.74,14.81/2.74}{
 \fill[rust] (\xx,\yy) circle (1.9pt);}
\end{tikzpicture}
\figcap{At $z$ the minimum coverage is two. In (a) $w_1$ meets $p,q$ and $w_2$ meets $p,r$. In (b) both outside intervals meet the same bridges $p,q$. The four additions still cost $4y$.}
\label{fig:coverage}
\end{figure}

If $\mu>0$, these additions pay for $\mu$ bridges meeting all of $Y$, even if different members of $Y$ met different intervals in $H$ (\fig{fig:coverage}). If $\mu=0$, we want a cut without bridges in the other graph as well. Accordingly, put
\[
 d=\begin{cases}
       y|Y| & \text{if }\mu>0,\\
       k+1 & \text{if }\mu=0.
    \end{cases}
\]
When $\mu>0$ we have $d\mu\le k$. We can use the deletions within $P_1$ and the additions between $Y$ and $P_1$ to pay for the cut. When $\mu=0$ some of these additions may still be needed, so we use only the deletions. The total cost of the edits set aside is
\begin{equation}\label{eq:charge}
 \Delta=x|E(G_1[P_1])\setminus E(H)|
       +\begin{cases}
           y|E_H(Y,P_1)| & \text{if }\mu>0,\\
           0             & \text{if }\mu=0.
         \end{cases}
\end{equation}
Only now do we know $d$. Since we marked for all costs, \lem{le:preserve} gives
\[
    \lambda_{P_2}(x,d)=\lambda_{P_1}(x,d)
       \le x|E_{G_1}(L_1,R_1)|+d|Q_1|\le\Delta\le k .
\]
The cap is inactive. Take a minimum cut $(L,Q,R)$ on $P_2$. Its cost is at most $\Delta$, although neither its crossing edges nor its bridges need coincide with those of the first cut.

\proofstep{Realizing the cut.}
Remove the intervals of $T_1$. Give each member of $T_2$ the interval $\{s\}$, $[s,t]$, or $\{t\}$ according as it belongs to $L,Q,R$. This restores all its input contacts outside $P_2$, since precisely the vertices of $\Din$ are required there and their intervals span $[s,t]$.

\emph{If $\mu=0$,} keep all intervals outside $T_1$ fixed. No terminal covers $z$, so $U$ lies to its left and $V$ to its right. The choice $d=k+1$ forces $Q=\varnothing$. Within $P_2$ the two sides are disjoint and each shares its own anchor. We pay only for crossing edges, at most $\Delta$. Outside $P_2$ each rebuilt interval meets exactly $\Din$. Any contacts between $Y$ and the terminals keep their old cost, which was excluded from $\Delta$. Neither outer covering set changes, since $\alpha,\beta$ are distinct from $s,t$.

\emph{If $\mu>0$,} the intervals of $P_1$ cover $[s,t]$. Neither outer anchor can lie there since its covering set is disjoint from $W_1$. Every vertex of $\Dout\setminus\Din$ covers an outer anchor and misses $s,t$, so it misses the whole segment.

Besides $\Din$, $Y$, and the terminals, the only intervals still meeting $[s,t]$ after removing $T_1$ belong to $W_1$ and lie strictly in $(s,t)$. In the input they miss $[b_1,b_2]$, since every vertex meeting it belongs to $P_1$ or $\Din$. Call those before $b_1$ in the input $B_L$ and those after $b_2$ in the input $B_R$.

Keep $\Din$ and $Y$ fixed. For vertices outside $T_1$ keep all portions outside $[s,t]$. Inside $[s,t]$, let the intervals of $L\cup B_L$ cover only $s$, those of $R\cup B_R$ cover only $t$, and those of $Q$ cover the whole segment. This agrees with the intervals already assigned to $T_2$.

A terminal in $U\setminus V$ can extend left of $s$ but cannot reach $t$ in $H$. Both permitted placements include $s$ and join its old left portion. The right side is symmetric, and $U\cap V\subseteq Q$. Since both outer anchors lie outside $[s,t]$, their covering sets stay unchanged.

\proofstep{Cost when $\mu>0$.}
Within $P_2$ we pay exactly $x|E_{G_2}(L,R)|$. Indeed, $L\cup Q$ share $s$, $Q\cup R$ share $t$, no interval in $L$ meets an interval in $R$, and additions within $W_2$ are free. The intervals in $Y$ meet precisely the bridges of $P_2$. These additions cost $y|Y||Q|=d|Q|$. The sum of the two charges is the cut cost, at most $\Delta$.

It remains to check contacts with $\Din$ and the two groups $B_L,B_R$. Every interval moved inside $[s,t]$ still meets all of $\Din$. A vertex of $B_L$ lay entirely in $(s,t)$ in $H$. In the input it ends before $b_1$, so it misses $T_1$, $V\setminus U$, and $B_R$. It has no input neighbor in $Y$ either. Its only possible input neighbors among the intervals it met were therefore in $B_L,U,\Din$. All these contacts survive at $s$. The argument for $B_R$ is symmetric. Any new contacts involving these two groups are within $W_2$ and are free. Every other pair outside $T_i$ keeps its previous status.

Thus the edits counted in~\eqnref{eq:charge} pay for the new cut, and no other charge increases. This proves the lemma in either direction.
\end{proof}

\subsection{Ordering Endpoints within Gaps}\label{sec:restore}

It remains to remove the extra intersections allowed by \lem{le:transfer}. We first illustrate why changing the interval representation only between the two inner anchors may not suffice.

\begin{figure}[!htb]
\hypertarget{view-fig:room}{}
\centering
\begin{tikzpicture}[x=.72cm,y=.67cm]
\foreach \d/\txt in {0/{(a) After the replacement},11.55/{(b) Restoring $c_1,c_2,c_3$}}{
\begin{scope}[shift={(\d,0)}]
\node[panel] at (-.34,4.13) {\txt};
\draw[cut] (3,3.62)--(3,.02) (9.5,3.62)--(9.5,.02);
\node[below] at (3,.02) {$s$};\node[below] at (9.5,.02) {$t$};
\foreach \name/\y in {u_1/3.36,u_2/2.70,b/2.04}
  \node[anchor=east] at (.42,\y) {$\name$};
\end{scope}}
\fill[ink!6] (.50,.08) rectangle (2.94,3.62);
\draw[iv,ink] (.77,3.36)--(8.05,3.36) (2.40,2.70)--(5.95,2.70);
\draw[iv,rust] (6.65,2.04)--(7.52,2.04);
\draw[iv,sea] (4.08,1.38)--(5.14,1.38) (4.08,.72)--(5.14,.72);
\node[anchor=west] at (5.27,1.38) {$d_1$};
\node[anchor=west] at (5.27,.72) {$d_2$};
\draw[black!30] (10.6,.1)--(10.6,4.34);
\begin{scope}[shift={(11.55,0)}]
\draw[iv,ink] (.77,3.36)--(5.55,3.36) (2.40,2.70)--(8.05,2.70);
\draw[iv,rust] (1.26,2.04)--(2.04,2.04);
\draw[iv,sea] (4.08,1.38)--(7.50,1.38) (6.20,.72)--(7.05,.72) (6.20,.18)--(7.05,.18);
\node[anchor=west] at (7.63,1.38) {$c_1$};
\node[anchor=west] at (7.18,.72) {$c_2$};
\node[anchor=west] at (7.18,.18) {$c_3$};
\end{scope}
\end{tikzpicture}
\figcap{Reversing the replacement for $k=1$. Both copies $d_1,d_2$ meet $u_1,u_2$. Of the restored vertices, only $c_1$ meets both. Moving $b$ to the left of $s$ makes room for $c_2,c_3$ on the right.}
\label{fig:room}
\end{figure}

In \fig[(a)]{fig:room}, try to restore $c_1,c_2,c_3$ in place of the two copies while keeping everything outside $[s,t]$ fixed. The vertex $b$ must meet $u_1$ and miss $u_2$. For $c_2$ the requirements are reversed. Since $u_1,u_2$ both cover $s$, keeping $b$ inside $[s,t]$ forces $u_1$ to end later than $u_2$. But $u_1$ also starts earlier, so it contains $u_2$ and leaves no place for $c_2$. In \fig[(b)]{fig:room}, we move $b$ past $s$ and can let $u_2$ end later.

For the rest of the proof let $G$ be either input graph. Omit the subscript on $W$, the set of vertices lying strictly between the two outer columns $a,c$ in the input. The following lemma lets us turn the auxiliary model of \lem{le:transfer} into a solution.

\begin{lemma}\label{le:restore}
Let $a,c$ be a reserved outer pair in either input $G$. Suppose an auxiliary model of $G$ of cost at most $k$ has two distinct points covered by exactly $M_a\cup S$ and $M_c\cup S$, respectively. We can obtain an ordinary solution of no greater cost in polynomial time.
\end{lemma}

\begin{proof}[Safety of \RR{3}]
Given a solution on either side of the replacement, apply \lem{le:transfer} to obtain an auxiliary model on the other side. Its outer covering sets are precisely those required by \lem{le:restore}, which converts it into an ordinary solution. Neither step increases the cost. The two transformations may depend on $x,y$, whereas \RR{3} selects the group using only $G$ and $k$.
\end{proof}

It remains to prove \lem{le:restore}. We first put the movable endpoints in input order wherever this leaves their contacts with fixed intervals unchanged. The exchanges in \sectpair{sec:exchanges}{sec:separate} handle the remaining intersections.

\proofstep{Three parts of the line.}
Write
\[
       A=M_a\setminus M_c,\qquad B=M_c\setminus M_a,\qquad C=(M_a\cap M_c)\cup S .
\]
All input neighbors of $W$ outside $W$ lie in $\Dout=A\cup B\cup C$. Moreover, $C$ is complete to $W$ since $M_a\cap M_c$ spans the region between the outer columns and each vertex of $W$ has neighborhood $S$ in $X$.

Orient the auxiliary model so that the two points are $\alpha<\beta$ with covering sets $A\cup C$ and $B\cup C$. Break ties by placing starts before ends, with a tied anchor between them. This preserves intersections and covering sets and makes all endpoints distinct.

Every vertex outside $\Dout$ misses both anchors. It lies in one of the three parts below and will stay in that part. In each part, let $W_0$ be the vertices of $W$ there and let $E$ be all other vertices there outside $\Dout$. We fix the intervals of $E$. Every contact of $W_0$ with $E$ is an addition costing $y$.

We may move both endpoints of each member of $W_0$. \tab{tab:movable} lists the other endpoints that can move in each part. A left boundary interval reaches the part from its left anchor, and a right boundary interval reaches it from its right anchor.
\begingroup
\setlength{\intextsep}{\topsep}
\begin{table}[H]
\centering
\tabcap{Movable endpoints of boundary intervals in the three parts.}\label{tab:movable}
\begin{tabular}{@{}lll@{}}
\toprule
Part & Left boundary $A_0$ (move ends) & Right boundary $B_0$ (move starts)\\
\midrule
$(-\infty,\alpha)$ & $\varnothing$ & $A\cup C$\\
$(\alpha,\beta)$ & $A$ & $B$\\
$(\beta,+\infty)$ & $B\cup C$ & $\varnothing$\\
\bottomrule
\end{tabular}
\end{table}
\endgroup

Each boundary interval keeps its anchor, and $C$ spans the middle part. A contact involving $W_0$ or $E$ can change only in its own part. Among boundary vertices only pairs from $A$ to $B$ can change, and only in the middle. Thus we can treat the three parts independently.

\proofstep{The local input order.}
Fix one part. We need a reference order for the movable endpoints that realizes the input adjacencies within $W_0$, between $W_0$ and the boundaries, and between opposite boundaries. In the middle part, restrict the input intervals of $A,W_0,B$ to $[a,c]$. In the left part, reflect the input intervals of $A,W_0$ in $[a,c]$ so that $A$ is on the right. Give $C$ right boundary intervals meeting all of $W_0$. The right part is symmetric. Pairs on the same boundary already share an anchor and keep their charge. No assumption is made about input edges from $E$ to the boundary.

Write $I_i=[\ell_i,r_i]$ for these local input intervals, breaking ties as above. Write $i\prec j$ if $r_i<\ell_j$. We want to separate every such pair in $W_0$ in the auxiliary model.

\begin{localdef}
The endpoints of the fixed intervals in $E$ divide the current part into open \emph{gaps}, numbered $0,\ldots,2|E|$ from left to right. Write $p_i,q_i$ for the gap numbers of the start and end of $i\in W_0$, and $D_i=[p_i,q_i]$ for its range of gaps. For $w\in A_0$ we need only $q_w$, and for $w\in B_0$ only $p_w$.
\end{localdef}

A gap can lie inside a fixed interval. Two movable intervals visiting the same gap may still be disjoint. We put all movable endpoints within each gap in the local input order and do so again after every change of gap numbers.

\begin{proposition}\label{pr:gaps}
Sorting the endpoints within each gap in local input order does not increase the auxiliary cost. After sorting, an input edge $ij$ within $W_0$ is present exactly when $D_i\cap D_j\ne\varnothing$.
\end{proposition}
\begin{proof}
Sorting preserves contacts with $E$. For a pair involving a boundary interval, any comparison changed by sorting now agrees with the input. For an input edge $ij$ in $W_0$, disjoint ranges force the intervals to miss. If the ranges overlap, the only possible obstacle is that one interval ends in the gap where the other starts. Sorting puts the start before the end for this edge. Additional intersections within $W_0$ are free.
\end{proof}

For IED, any contact between $W_0$ and $E$ would cost $k+1$, so each interval of $W_0$ lies in one gap. Sorting already removes every extra intersection. In general, intervals may cross several gaps. It suffices to enforce
\begin{equation}\label{eq:goal}
              i\prec j\quad\Longrightarrow\quad q_i\le p_j
                    \qquad(i,j\in W_0).
\end{equation}
Equality suffices because the input order puts the end of $i$ before the start of $j$ in their common gap.\par

\begin{figure}[!htb]
\hypertarget{view-fig:gaps}{}
\centering
\begin{tikzpicture}[x=.94cm,y=.77cm]
\foreach \t/\name/\rend in {0/{(a) An inversion}/4.37,5.83/{(b) Ends in order}/2.82,11.66/{(c) Separated}/1.12}{
 \begin{scope}[shift={(\t,0)}]
 \node[panel] at (-.22,3.91) {\name};
 \fill[ink!6] (1.91,.38) rectangle (3.59,3.36);
 \draw[cut] (1.91,.38)--(1.91,3.36) (3.59,.38)--(3.59,3.36);
 \foreach \x/\n in {1.07/0,2.75/1,4.43/2}
    \node[below] at (\x,.38) {$\n$};
 \draw[iv,rulegray,line width=2pt] (1.91,2.96)--(3.59,2.96);
 \node[anchor=east,text=rulegray] at (.28,2.96) {$e$};
 \draw[iv,sea] (.56,2.01)--(\rend,2.01);
 \fill[sea] (\rend,2.01) circle (2pt);
 \draw[iv,ink] (1.51,1.06)--(3.20,1.06);
 \node[anchor=east,text=sea] at (.28,2.01) {$i$};
 \node[anchor=east,text=ink] at (.28,1.06) {$j$};
 \end{scope}}
\end{tikzpicture}
\figcap{For $i\prec j$, the endpoints of $e$ define gaps $0,1,2$. In (a) $q_i>q_j$. In (b) $q_i=q_j$ but the intervals still meet. In (c) $q_i=p_j=0$ and the input order in gap $0$ separates them.}
\label{fig:gaps}
\end{figure}

Moving the start of $j$ to gap $q_i$ is impossible if $j$ already ends before that gap. We therefore first ensure that $q_i\le q_j$ whenever $i\prec j$, and then strengthen this condition to $q_i\le p_j$ (\fig{fig:gaps}).

\subsection{Ordering the Right Endpoints}\label{sec:exchanges}

Fix a part of the line with the notation of \sect{sec:restore}. The averaging argument for interval completion~\cite[Lemma~3.3]{SBX26} orders endpoints while keeping all input edges. Here some edges may already be missing. We use the recovery of one such edge to offset the loss of another. In the first exchange this compensation can occur across different trials. In the second it occurs within a single move.

Both exchanges use the same boundary comparison. For $w\in A_0$ and $i\in W_0\cup B_0$, the intervals meet if $p_i<q_w$ and miss if $p_i>q_w$. At equality the input order gives the correct adjacency. If $\ell_i<\ell_j$, assigning the smaller start gap to $i$ and the larger to $j$ cannot increase the total charge at $w$. If $w$ sees both or neither in the input, the sum is unchanged. Otherwise $w$ sees only $i$, so both comparisons favor that assignment. The reflected comparison holds for ends at $B_0$.

We first use this comparison to put the right endpoints of disjoint input intervals in order.

\begin{lemma}\label{cl:ordered}
In polynomial time, without increasing the auxiliary cost, we can enforce
\begin{equation}\label{eq:weak}
        i\prec j\quad\Longrightarrow\quad q_i\le q_j
                    \qquad(i,j\in W_0).
\end{equation}
\end{lemma}
\begin{proof}
An \emph{inversion} is a pair $i\prec j$ with $q_i>q_j$. Sorting their start gaps and their end gaps would give the valid ranges
\[
       [\min\{p_i,p_j\},q_j]\quad\text{for }i,\qquad
       [\max\{p_i,p_j\},q_i]\quad\text{for }j .
\]
Sorting this pair alone can lose several input edges. Instead, try each $v\in W_0$ as a \emph{pivot}, starting each trial from the same model. Keep $v$ fixed. For every inversion involving $v$, give only the other vertex its proposed range in the display. All moved ranges now end at $q_v$. By \prp{pr:gaps}, every input edge between moved vertices is present after the move.

For example, let $i_1,i_2$ intersect in the input, let both precede $j$, and let $z$ meet all three. Put $i_1,i_2,z$ in gap $2$ and $j$ in gap $0$. Only $zj$ is missing. Sorting $i_1,j$ alone would recover $zj$ but lose $i_1i_2$ and $i_1z$.

Consider the four trials, counting only edges among these vertices. With $j$ as pivot, both $i_1$ and $i_2$ move to gap $0$. We lose $i_1z$ and $i_2z$, so the cost increases by $2x$. With either $i_1$ or $i_2$ as pivot, $j$ moves to gap $2$ and recovers $zj$, saving $x$ in each trial. The trial at $z$ changes nothing. The changes sum to zero, and we carry out just one improving trial.\par

We show that the sum of cost changes over all pivots is nonpositive. For each inversion $i\prec j$, pair the move of $i$ at pivot $j$ with the move of $j$ at pivot $i$. Together they sort the two starts and the two ends. In particular, they preserve the number of ranges meeting any fixed range $[a,b]$, since this number is
\begin{equation}\label{eq:range}
       2-[q_i<a]-[q_j<a]-[p_i>b]-[p_j>b],
\end{equation}
where brackets denote indicators.

\proofstep{Fixed intervals and boundaries.}
A fixed interval in $E$ covers a consecutive range of whole gaps. A movable interval meets it exactly when their ranges intersect. By~\eqnref{eq:range}, the two moves have total change zero for this fixed interval, since each contact costs $y$. At either boundary the comparison above gives a nonpositive total change.

\proofstep{Edges within $W_0$.}
We have already dealt with edges whose endpoints both move. Consider an input edge $iz$ for which only $i$ moves at pivot $j$. The pivot is disjoint from $i$ in the input, so $z\ne j$.

If $z$ is also an input neighbor of $j$, it stays fixed in both trials at $i,j$. Apply~\eqnref{eq:range} to $D_z$. By \prp{pr:gaps}, meeting $D_z$ is equivalent to retaining the corresponding input edge. Thus the changes on $iz$ at pivot $j$ and on $jz$ at pivot $i$ sum to zero. These terms pair off uniquely, since each identifies the pivot, the moving endpoint, and the fixed endpoint.

Otherwise $i,z$ lie on the same side of $j$ in the input. If both precede $j$, stationarity of $z$ gives $q_z\le q_j$. The move starts $i$ no later and sets its end to $q_j$, preserving any contact with $D_z$. If both follow $j$, then $q_z\ge q_j$ and the old range of $i$ ends before $q_j$. If $D_z$ met that range, it contains $q_j$ and meets the new range as well. Thus no edge is lost in this case. Extra intersections within $W_0$ are free.

\proofstep{Progress.}
For a pivot $v$, all predecessors take the minimum of their end gap and $q_v$, and all successors take the maximum. Consider $i\prec j$ with $q_i\le q_j$. If $j\prec v$, both take minima. If $v\prec i$, both take maxima. Otherwise $q_i$ can only decrease and $q_j$ can only increase. No new inversion appears.

Every pivot involved in an inversion removes at least one, and the other trials change nothing. Since the sum of changes is nonpositive, some trial removing an inversion has nonpositive cost change. We can find it by comparing all trials at the given costs. At most $\binom{|W_0|}{2}$ such moves suffice.
\end{proof}

\subsection{Separating Disjoint Intervals}\label{sec:separate}

For $u\prec v$, condition~\eqnref{eq:weak}, enforced by \lem{cl:ordered}, gives $q_u\le q_v$. To put $u$ entirely to the left of $v$, it suffices to have $q_u\le p_v$. In \fig[(b)]{fig:starts}, shortening $u$ to the start gap of $v$ would lose the input edge $uz$. Exchanging the start gaps of $z$ and $v$ first lets us keep $uz$ when we shorten $u$. The exchange loses $vi$, but recovering $zi$ offsets this loss.

\begin{figure}[!htb]
\hypertarget{view-fig:starts}{}
\centering
\begin{tikzpicture}[x=.5cm,y=.8cm]
\foreach \d/\txt in {0/{(a) Input},10.65/{(b) Before the exchange},21.3/{(c) After both moves}}{
\begin{scope}[shift={(\d,0)}]
\node[panel] at (-.15,3.61) {\txt};
\foreach \row/\name in {2.87/u,2.19/v,1.51/z,.83/i}
 \node[anchor=east] at (.43,\row) {$\name$};
\end{scope}}
\draw[cut] (4.76,.46)--(4.76,3.17);
\node[below] at (4.76,.46) {$\xi$};
\draw[iv,ink] (.86,2.87)--(4.76,2.87) (5.86,2.19)--(9.27,2.19);
\draw[iv,sea] (3.28,1.51)--(7.78,1.51);
\draw[iv,rust] (4.18,.83)--(6.54,.83);
\foreach \d/\vloc/\zloc/\uloc in {10.65/2.44/6.12/8.22,21.3/6.52/2.44/5.72}{
\begin{scope}[shift={(\d,0)}]
\foreach \e/\txt in {2.44/p,6.12/t,8.22/q}{
 \fill[ink!8] (\e-.73,.44) rectangle (\e+.73,3.17);
 \node[below] at (\e,.44) {$\txt$};}
\draw[iv,ink] (.86,2.87)--(\uloc,2.87) (\vloc,2.19)--(9.27,2.19);
\draw[iv,sea] (\zloc,1.51)--(8.94,1.51);
\draw[iv,rust] (1.48,.83)--(4.46,.83);
\fill[ink] (\vloc,2.19) circle (2.1pt);
\fill[sea] (\zloc,1.51) circle (2.1pt);
\end{scope}}
\draw[densely dotted,ink!65,line width=.9pt] (27.04,2.87)--(29.52,2.87);
\draw[ink,line width=.85pt] (27.02,2.78)--(27.02,2.96);
\end{tikzpicture}
\figcap{In (a), $\xi=r_u$. In (b), $p=p_v$, $t=p_z$, and $q=q_u$. In (c), after we remove the dotted tail, $u$ ends and $v$ starts in gap $t$, in that order.}
\label{fig:starts}
\end{figure}

\begin{lemma}\label{le:separate}
Suppose $q_i\le q_j$ whenever $i\prec j$ in $W_0$. In polynomial time we can achieve $q_i\le p_j$ for every such pair without increasing the auxiliary cost.
\end{lemma}
\begin{proof}
Call $v\in W_0$ a \emph{successor} of $u\in W_0$ if $u\prec v$. Process the vertices of $W_0$ in increasing order of their input right endpoints, skipping vertices without successors. Once we process $i$, we maintain $q_i\le p_v$ for every successor $v$ of $i$. Until a vertex is processed, its end gap stays fixed.

\proofstep{One round.}
For the current vertex $u$, put $\xi=r_u$ and $q=q_u$. Every successor $v$ of $u$ is also a successor of each previously processed vertex. Moreover, $u$ and $v$ still have the end gaps given by \lem{cl:ordered}. Thus for every such $v$,
\begin{equation}\label{eq:first}
       q_i\le p_v\quad\text{for all $i\in W_0$ with $r_i<\xi$},
       \qquad q\le q_v .
\end{equation}

We want $u$ to end by the earliest start gap of its successors. To retain an input edge $ui$, both $u$ and $i$ must start by then. If $i\in W_0\cup B_0$ and $r_i<\xi$, then $i\in W_0$ and $p_i\le q_i\le p_v$ for every successor $v$ of $u$. The remaining neighbors in $W_0\cup B_0$ cover $\xi$ in the input. Only those starting by gap $q$ can still meet $u$. We therefore fix the set
\[
           K=\{z\in W_0\cup B_0:\ \xi\in I_z,\ p_z\le q\}.
\]
It contains $u$ itself and none of its successors.

Inspect each pair $(z,v)$ with $z\in K$ and $v$ a successor of $u$ once, in any order. If $p_v<p_z$, exchange their current start gaps. After the scan, let $p_*$ be the smallest start gap of a successor of $u$ and set $q_u=\min\{q,p_*\}$.

\proofstep{Exchanging the starts.}
Starts in $K$ only move earlier, and starts of successors only move later. Hence $p_z\le p_v$ remains true once the pair has been inspected, so a single scan suffices. In particular, every member of $K$, including $u$, starts by the new end gap of $u$.

During the scan, all end gaps stay fixed and the start gaps of successors can only increase, so~\eqnref{eq:first} continues to hold. Just before an exchange, write $p=p_v$ and $t=p_z$. We have
\[
                 p<t\le q\le q_v .
\]
Hence $v$ can start in gap $t$. Moving $z$ to gap $p$ preserves all earlier separations, since every processed interval ends by $p$. This also covers the case $z=u$.

\begin{claim}\label{cl:startswap}
For $z\in K$ and a successor $v$ of $u$ with $p_v<p_z$, exchanging $p_z$ and $p_v$ does not increase the auxiliary cost.
\end{claim}
\begin{claimproof}
Suppose delaying $v$ loses an input edge $vi$ with $i\in W_0\setminus\{z,v\}$. Then $p\le q_i<t\le q$. In the input, $i$ meets $v$, so $r_i\ge\ell_v>\xi$. Since $q_i<q$, \eqnref{eq:first} rules out $i$ as a successor of $u$, giving $\ell_i\le\xi$. Thus $i$ covers $\xi$ in the input, just as $z$ does (\fig[(a)]{fig:starts}).

Consequently $zi$ is an input edge. It was missing since $q_i<t$, and advancing $z$ restores it since $p\le q_i$. At equality the input order within the gap puts the start of $z$ before the end of $i$. Thus for each lost edge $vi$ we recover a distinct edge $zi$, saving exactly the deletion cost $x$.

The intervals of $z$ and $v$ still reach gap $t$, so they retain $zv$ if it is an input edge. If $z\in W_0$, any extra intersection within $W_0$ is free. If $z\in B_0$, its input interval covers $\xi$ and extends to the right boundary, so it meets $v$ in the input. Every input nonneighbor $i\in W_0$ of such a $z$ has $r_i<\ell_z\le\xi$ and hence $q_i\le p$. Even at equality $i$ ends before $z$ starts. Thus advancing $z$ creates no paid addition to $W_0$.

Contacts of $v$ with the other right boundary intervals depend only on its end. At the left boundary, $\ell_z\le\xi<\ell_v$, so assigning the earlier start to $z$ cannot increase the cost by the boundary comparison in \sect{sec:exchanges}.

Finally, any fixed interval in $E$ newly met by $z$ ends between the old and new starts of $v$. It used to meet $v$ and now misses it. Since $v$ has no input neighbor in $E$, this saves $y$, enough to pay for the new contact.
\end{claimproof}

\proofstep{Shortening $u$.}
Suppose shortening $u$ loses an input edge $ui$ with $i\in W_0\cup B_0$. Then $p_*<p_i\le q$. The input interval of $i$ must cover $\xi$, since otherwise $i\in W_0$ and $p_i\le q_i\le p_*$ by~\eqnref{eq:first}. No start outside $K$ moved earlier, so $i$ must belong to $K$. This contradicts $p_i\le p_*$ after the scan.

Contacts with $A_0$ depend only on the start of $u$, and $u$ has no input neighbor in $E$. Thus shortening $u$ separates it from all its successors without increasing the cost or disturbing earlier separations. Each round inspects at most $|K||W_0|$ pairs, so the procedure takes polynomial time.
\end{proof}

\begin{proof}[Proof of \lem{le:restore}]
In each of the three parts, sort the endpoints within each gap and apply \lem{cl:ordered} and \lem{le:separate}. By~\eqnref{eq:goal}, vertices of $W$ in the same part are now disjoint whenever they are nonadjacent in the input. Vertices of $W$ in different parts already have disjoint intervals. No free addition remains, so the ordinary cost is at most the initial auxiliary cost.
\end{proof}

\section{Conclusion}\label{sec:conclusion}

In this paper, we introduce a unified model for three classical graph modification problems by assigning possibly different positive integer costs to edge deletions and edge additions. For modification into interval graphs, we obtain the first polynomial kernel for \textsc{Weighted Interval Edge Editing}. Our result directly yields the first polynomial kernels for both \textsc{Interval Edge Deletion} and \textsc{Interval Edge Editing}, and substantially improves the deterministic kernel size for \textsc{Interval Edge Completion}.

We believe that this unified model is of interest in its own right. From a practical perspective, deleting an existing edge and adding a missing edge may naturally incur different costs, which makes it reasonable to assign different weights to these two operations. From a theoretical perspective, the edge deletion, edge completion, and edge editing variants of graph modification problems have traditionally been studied separately. This unified model provides an opportunity to investigate all three variants within a common framework, potentially revealing shared structural properties and algorithmic techniques.

An interesting direction for future research is to extend this unified approach to graph modification problems for other target graph classes. As for WIEE itself, a natural question is whether it admits a single-exponential parameterized algorithm. A single-exponential algorithm for WIEE would resolve the question raised by Crespelle et al.~\cite{CDFG23} for IED and simultaneously yield a single-exponential algorithm for IEE.

\section{AI statement}
We initially sought polynomial kernels for \IED{} and \IEE{} separately, using a series of AI models from GPT-6 Astra to GPT-6.3 Astra. Shortly after its release, GPT-6.3 Astra proposed a polynomial kernel for each problem. We then asked whether a single polynomial kernelization algorithm could handle both problems as well as \IEC{}. Further discussions with the model led to the more general result for \WIEE{} presented in this paper. We used GPT-6.3 Astra to organize the results. We simplified and rewrote the proofs based on our own understanding. We also used this model to polish the text and create schematic figures. The authors take full responsibility for the content and correctness of the paper.

\phantomsection

\end{document}